\documentclass[twocolumn,aps,prc,superscriptaddress]{revtex4-2}
\usepackage{amssymb} 
\usepackage{amsmath,bm} 
\usepackage{graphicx} 
\usepackage[normalem]{ulem} 
\usepackage{multirow} 
\usepackage[colorlinks,linkcolor=blue,urlcolor=blue,citecolor=blue]{hyperref} 
\usepackage{lipsum} 
\usepackage[usenames, dvipsnames]{xcolor} 
\usepackage{tensor} 
\usepackage{isotope} 
\usepackage{amsmath} 
\usepackage{comment} 
\usepackage{physics}

\usepackage{xspace}
\usepackage{epsfig} 
\usepackage{fancyhdr}
\usepackage{pslatex}   
\usepackage{xcolor}
\usepackage{color} 

\usepackage{mathtools}

\allowdisplaybreaks

\newcommand{\sixj}[6]{\begin{Bmatrix}#1&#2&#3\\#4&#5&#6\end{Bmatrix}}
\newcommand{\thrj}[6]{\begin{pmatrix}#1&#2&#3\\#4&#5&#6\end{pmatrix}}
\newcommand{\cg}[6]{\langle #1 #2,\,#3 #4\mid #5 #6\rangle}

\renewcommand{\sout}{\bgroup \color{red} \ULdepth=-.5ex \ULset}

\begin{document}

\title{Global spin alignment of unstable nuclei with mass numbers $4\leq A\leq 8$}
\author{Zhong-Yuan Sun}
\affiliation{Key Laboratory of Nuclear Physics and Ion-beam Application~(MOE), Institute of Modern Physics, Fudan University, Shanghai $200433$, China} 
\affiliation{Shanghai Research Center for Theoretical Nuclear Physics, NSFC and Fudan University, Shanghai 200438, China}

\author{Kai-Jia Sun} 
\email[Contact author: ]{kjsun@fudan.edu.cn} 
\affiliation{Key Laboratory of Nuclear Physics and Ion-beam Application~(MOE), Institute of Modern Physics, Fudan University, Shanghai $200433$, China} 
\affiliation{Shanghai Research Center for Theoretical Nuclear Physics, NSFC and Fudan University, Shanghai 200438, China}

\begin{abstract}
We extend the study of spin polarization effects from hadrons to unstable nuclei with mass numbers $4\leq A\leq 8$. Under the assumption of local thermal equilibrium in a vortical fluid, we derive a general formula for the angular distribution of the daughter nucleus in two-body decays, expressed in terms of Legendre polynomials. We find that the expansion coefficients are proportional to the corresponding Fano statistical tensors, which characterize the spin alignment of the parent nuclei. These results provide references for future experimental measurements.
\end{abstract}
\maketitle
\pagestyle{plain}
\emph{Introduction.}{\bf ---} Hot and dense matter produced in non-central relativistic heavy-ion collisions carries substantial orbital angular momentum, part of which can be transferred to the spins of quarks and antiquarks through spin-orbital coupling, giving rise to the global spin polarization of final-state hadrons~\cite{Liang:2004ph,Liang:2004xn,Voloshin:2004ha,Betz:2007kg,Becattini:2007sr,Gao:2007bc}. This phenomenon has been experimentally established through measurements of the global polarization of $\Lambda$ and $\bar{\Lambda}$ hyperons by the STAR Collaboration~\cite{STAR:2017ckg,STAR:2018gyt}, while  measurements by ALICE at the LHC are consistent with zero within uncertainties~\cite{ALICE:2019onw}, as expected at higher collision energies. The collision-energy dependence of measured $\Lambda$ polarization can be reasonably reproduced by various theoretical calculations~\cite{Karpenko:2016jyx, Li:2017slc, Sun:2017xhx, Wei:2018zfb, Deng:2021miw, Yi:2026rbz, Li:2026udm}. In addition, STAR and ALICE observed a second-harmonic sine modulation of the longitudinal polarization of $\Lambda$ and $\bar{\Lambda}$ hyperons relative to the second-order event plane~\cite{STAR:2019erd, ALICE:2021pzu}, stimulating extensive theoretical investigations~\cite{Xia:2018tes, Fu:2020oxj, Becattini:2017gcx, Liu:2019krs, Wu:2019eyi, Becattini:2021iol,Fukushima:2026lzd}.

Beyond the vector polarization of spin-$\frac{1}{2}$ hyperons, the spin alignment of vector mesons provides another important observable of spin dynamics in relativistic heavy-ion collisions~\cite{Chen:2024afy}. Early studies predicted that the polarization of quarks and antiquarks could lead to spin alignment of vector mesons during hadronization~\cite{Liang:2004xn}. More recently, the STAR Collaboration observed a significant deviation of the  element $\rho_{00}$ of spin density matrix from its unpolarized value of 1/3 for $\phi$ mesons in Au+Au collisions~\cite{STAR:2022fan}. The magnitude of this signal is difficult to explain using  conventional mechanisms based on fluid vorticity or electromagnetic fields~\cite{Yang:2017sdk, Sheng:2019kmk, Sheng:2022ssp, Wei:2023pdf, Yang:2024fkn, Zhang:2024mhs}, motivating the exploration of alternative mechanisms~\cite{Sheng:2022wsy, Wagner:2022gza, Kumar:2023ghs, Sheng:2024kgg, Dong:2026uvl}. One proposed explanation involves fluctuating strong-interaction fields, whose anisotropic correlations can generate $\phi$-meson spin alignment through correlated polarizations of strange quarks and antiquarks~\cite{Sheng:2022wsy, Sheng:2023urn, Sheng:2025bqy}. Thus, vector-meson spin alignment may provide a sensitive probe of spin correlations between quarks and antiquarks~\cite{Sheng:2025puj}.

The study of spin phenomena can be further extended from hadrons to light (anti-)(hyper-)nuclei, which may acquire nonzero polarization through the coalescence of polarized nucleons and hyperons at kinetic freeze-out~\cite{Liu:2023nkm, Sun:2025oib, Liu:2026twp, Zheng:2025ngn}.  In particular, the spin polarization of (anti-)hypertriton offers a unique opportunity to decipher their internal spin structure and  spin quantum number~\cite{Sun:2025oib}. Joint measurements of hypertriton and $\Lambda$ polarizations may also provide a means of extracting the proton spin polarization~\cite{Liu:2026twp}.  At intermediate collision energies,  the spin alignment of deuteron  and the polarizations of tritons and $^{3}\mathrm{He}$~\cite{Liu:2023nkm} can serve as sensitive probes  of the in-medium spin-orbital interaction. Moreover, because the production yields of $\Lambda$ hyperons and hypernuclei become increasingly small in this energy regime, the spin alignment of unstable nuclei, such as ${}^{4}\mathrm{Li}$, may offer an alternative means of probing the spin polarization of nuclear matter~\cite{Zheng:2025ngn}. These considerations motivate extending the investigation of spin alignment to   unstable light nuclei, whose spin information can be accessed through the angular distributions of their decay products.

In the present study, we systematically investigate the global spin alignment of unstable light nuclei with mass numbers $4\leq A\leq 8$ through their two-body strong decays.  Within the framework of local thermal equilibrium in a vortical fluid, we derive a general expression for these angular distributions in terms of Legendre polynomials and establish their connection to the Fano statistical tensors characterizing the spin alignment of the parent nucleus. We further obtain analytical expressions for the polar-angle distributions in the small-polarization limit and apply the formalism to selected nuclear states with $4\leq A\leq 8$. Our results provide theoretical references for probing the global spin alignment of unstable nuclei through their decay products in relativistic heavy-ion collisions.

\emph{Angular distribution in two-body strong decay.}{\bf ---}Throughout this work, we use $L$, $S$, $J^{\pi}$ to denote, respectively, the relative orbital angular momentum between two daughter particles, their total spin, the spin-parity of the parent nucleus. We use $L\otimes S$ to indicate the corresponding $LS-$coupling scheme.

For a two-body nuclear decay, the normalized angular distribution of one daughter particle in the rest frame of the parent nucleus is given by~\cite{pilkuhn1967interaction}
\begin{equation}
\label{eq:Angular distribution} 
    \frac{dN}{d\Omega}=\frac{\text{Tr}[\hat{T} \hat{\rho} \hat{T}^\dagger]}{\int  d\Omega ~ \text{Tr}[\hat{T} \hat{\rho} \hat{T}^\dagger] },
\end{equation}
where $\hat{T}$, $\hat{\rho} $, and $\Omega=(\theta,\phi)$ denote the decay operator, the spin density matrix of the parent nucleus, and the emission direction (the polar and azimuthal angles) of the daughter particle, respectively.

Consider a parent nucleus with total angular momentum $J$ and spin projection $M$, which decays into two daughter particles with spins $s_1$ and $s_2$.  The decay amplitude can be expressed by 
\begin{equation}
T_{m_1m_2;M}(\theta,\phi)=\langle s_1m_1,s_2m_2;\theta,\phi|\hat{T}|JM \rangle,
\end{equation}
where $m_1$ and $m_2$ are the spin projections of the daughter particles. In the following, we explicitly consider only the spin degrees of freedom; all other degrees of freedom are assumed to contribute a common spin-independent factor that cancels in the normalized angular distribution. Conservation of angular momentum allows the decay amplitude to be expanded in the (LS)-coupling basis as
\begin{align}
T_{m_1m_2;M}(\theta,\phi)
&=
\sum_{L,S} A_{LS}
\sum_{m_L,m_S} 
\langle s_1m_1,s_2m_2|Sm_S\rangle \notag\\
& \qquad \quad
\times \langle Lm_L,Sm_S|JM\rangle
Y_{Lm_L}(\theta,\phi),
\end{align}
where $m_L$ and $m_S$ are the projections of the relative orbital angular momentum and total spin, respectively, and $A_{LS}$ is the amplitude of the corresponding partial wave.

For the case that a single $LS$ partial wave dominates and the parent spin density matrix is diagonal, the normalized angular distribution can be expressed in terms of the  Fano statistical tensor formalism~\cite{Fano:1957zz, PhysRev.108.362, FanoRacah1959}(see Appendix~\ref{Apendix_A}):
\begin{equation}
\mathcal W(\theta,\phi)=\frac{1}{4\pi}
\sum_{\substack{\ell=0\\\ell\ \mathrm{even}}}^{\text{min}(2L,2J)}
(2\ell+1)C_{\ell}(L,S,J)\frac{\textbf{Tr}[\rho \hat{T}^{(\ell)}_0]}{\langle J||\hat{T}^{(\ell)}||J\rangle} P_\ell(\cos\theta),
\label{angular-distribution-body-text}
\end{equation}
where $\hat{T}^{(\ell)}_0$ denotes the zeroth component of the rank-$\ell$ irreducible spherical tensor operator, $\langle J||\hat{T}^{(\ell)}||J\rangle$ is its reduced matrix element, and $P_{\ell}(\cos{\theta})$ is the Legendre polynomial of degree $\ell$. The ratio $\mathbf{Tr}[\rho \hat{T}^{(\ell)}_0]/\langle J||\hat{T}^{(\ell)}||J\rangle$ is  the Fano  statistical tensor of rank $\ell$~\cite{Devanathan2002, PhysRev.108.362, FanoRacah1959}, which characterizes the population imbalance among the magnetic substates of the parent nucleus. The channel-dependent coefficient $C_\ell(L,S,J)$ is given by
\begin{equation}
\begin{aligned}
C_\ell(L,S,J)
={}&(-1)^{J+S+\ell}(2J+1)(2L+1)
\begin{pmatrix}
L&L&\ell\\
0&0&0
\end{pmatrix}
\begin{Bmatrix}
L&J&S\\
J&L&\ell
\end{Bmatrix},
\end{aligned}
\label{c_l}
\end{equation}
where \(\bigl(\begin{smallmatrix}
j_1 & j_2 & j_3\\
m_1 & m_2 & m_3
\end{smallmatrix}\bigr)\) and \(\bigl\{\begin{smallmatrix}
j_1 & j_2 & j_3\\
j_4 & j_5 & j_6
\end{smallmatrix}\bigr\}\) represent the Wigner 3j and Wigner 6j symbols, respectively.

Because the angular distribution is axially symmetric for a diagonal spin density matrix, integration over the azimuthal angle gives the polar-angle distribution $W(\theta)=\int d\phi \mathcal W(\theta,\phi)$. Only even-rank statistical tensors contribute to the two-body decay angular distribution. Consequently, this observable is sensitive to the spin alignment of the parent nucleus, rather than its vector polarization. The allowed tensor ranks are further restricted by $\ell\leq\min(2L,2J)$. In particular, the angular distribution is exactly isotropic for $J=0$ or 1/2, as well as for $L=0$, because only the rank-zero contribution is allowed. Interestingly, exact isotropy can also arise for specific nontrivial angular-momentum configurations. For example, when $J=S=3/2$ and $L=2$, the rank-two coefficient vanishes, while higher even-rank contributions are forbidden. The decay distribution is therefore isotropic even if the parent nucleus possesses nonzero spin alignment.

The spin density matrix of the parent nucleus can be constructed within different theoretical frameworks. Here, we adopt a thermal description in which the nucleus is assumed to be in local thermal equilibrium with a vortical medium. In the nonrelativistic limit, the density operator for a system in a rotating thermal bath with temperature $T$ and angular velocity $\mathbf \omega$ is given by~\cite{Becattini:2016gvu}.
\begin{equation}
    \hat{\rho} = \frac{1}{Z}\exp{-\beta (\hat{H}-\boldsymbol{\omega} \cdot \hat{\boldsymbol{J}} )},
\end{equation}
where $\beta=\tfrac{1}{T}$, $\hat{H}$ is the Hamiltonian,  and $\hat{\boldsymbol{J}
}$  is the total angular-momentum operator of the parent nucleus.  The partition function is $Z = \operatorname{Tr} \left[ \exp{-\beta (\hat{H}-\boldsymbol{\omega} \cdot \hat{\boldsymbol{J}} )}\right]$.  In the present calculation, we focus exclusively on the spin-vorticity coupling and neglect other spin-dependent interactions. Tracing over the spin-independent degrees of freedom then yields the spin density matrix
\begin{equation}
    \hat{\rho}_{\text{spin}} = \frac{1}{Z_{\text{spin}}}\exp{\beta \boldsymbol{\omega} \cdot \hat{\boldsymbol{J}}},
\end{equation}
where $Z_{\text{spin}} = \operatorname{Tr} \left[ \exp{\beta \boldsymbol{\omega} \cdot \hat{\boldsymbol{J}}} \right]$.  

Choosing the direction of the angular velocity $\mathbf \omega$ as that of the spin quantization axis, the matrix elements of the spin density matrix become
\begin{equation}
\label{density-matrix}\left(\hat{\rho}_{\text{spin}}\right)_{mn} = \tfrac{1}{Z_{\mathrm{spin}}} \delta_{mn}e^{\tfrac{\omega}{T}\, m}, \: m,n=-J,-J+1,\ldots,J,
\end{equation}
This thermal density matrix provides an estimate of the spin polarization induced by the vorticity. For a particle with spin $J$, the vector polarization is given, to leading order in $\omega/T$, by $P_J=\langle J_z\rangle/J=\tfrac{J+1}{3}\tfrac{\omega}{T}+O[(\omega/T)^3]$~\cite{Becattini:2016gvu}. For spin-$\tfrac12$ nucleons, their polarization is given by $P_N=\omega/(2T)$ , to leading order in $\omega/T$. Hereafter we adopt $P=\omega/(2T)$ as the   small expansion parameter throughout this work. Substituting the thermal density matrix into  Eq.~\eqref{angular-distribution-body-text}  and retaining terms up to order $P^2$, we obtain the polar-angle distribution (see Appendix~\ref{Appendix_B})
\begin{equation}
\label{eq:general_angular_distribution-body-text}
W(\theta)=\frac12\left[1+C_{JLS}P^2(1+3\cos2\theta)\right]+O(P^4),
\end{equation}
where the channel-dependent coefficient $C_{JLS}$ is given by
\begin{equation}
\label{eq:closed_coefficient}
C_{JLS}=\frac{4J(J+1)L(L+1)-3K(K-1)}{12[4L(L+1)-3]} 
\end{equation}
with $K=J(J+1)+L(L+1)-S(S+1)$. A positive (negative) value of $C_{JLS}$ corresponds to an enhancement of daughter-particle emission along (perpendicular to) the vorticity direction. Thus, the decay angular distribution provides access to the spin alignment of the parent nucleus. Importantly, the magnitude and sign of the anisotropy depend not only on the spin of the parent nucleus but also on the angular-momentum configuration of the decay channel.

\begin{table*}[t]
\centering
\small
\setlength{\tabcolsep}{3pt}
\renewcommand{\arraystretch}{1.18}
\setbox0=\hbox{%
\begin{tabular}{|c|c|c|c|c|c|c|}
\hline
$J^\pi$ & $E$ (MeV) & structure & $L$ & $S$ & decay mode & $\tfrac{dN}{\sin\theta\,d\theta}$ \\
\hline
$^4\mathrm{H}(2^-)$ & g.s. & $^3\mathrm{H}(\tfrac{1}{2}^+)-\mathrm{n}(\tfrac{1}{2}^+)$ & 1 & 1 & $^4\mathrm{H}\rightarrow {}^3\mathrm{H}+\mathrm{n}$(100\%) & $\tfrac{1}{2}-\tfrac{7}{20}P^2(1+3\cos{2\theta})$ \\
\hline
$^4\mathrm{H}(1^-)$ & 0.31 & $^3\mathrm{H}(\tfrac{1}{2}^+)-\mathrm{n}(\tfrac{1}{2}^+)$ \textsuperscript{a} & 1 & 1 & $^4\mathrm{H}\rightarrow {}^3\mathrm{H}+\mathrm{n}$(100\%) & $\tfrac{1}{2}+\tfrac{1}{12}P^2(1+3\cos{2\theta}) $ \\
\hline
$^4\mathrm{H}(0^-)$ & 2.08 & $^3\mathrm{H}(\tfrac{1}{2}^+)-\mathrm{n}(\tfrac{1}{2}^+)$ & 1 & 1 & $^4\mathrm{H}\rightarrow {}^3\mathrm{H}+\mathrm{n}$(100\%) & $\tfrac{1}{2}$ \\
\hline
$^4\mathrm{H}(1^-)$ & 2.83 & $^3\mathrm{H}(\tfrac{1}{2}^+)-\mathrm{n}(\tfrac{1}{2}^+)$ \textsuperscript{b} & 1 & 0 & $^4\mathrm{H}\rightarrow {}^3\mathrm{H}+\mathrm{n}$(100\%) & $\tfrac{1}{2}-\tfrac{1}{6}P^2(1+3\cos{2\theta}) $ \\
\hline
$^4\mathrm{He}(0^+)$ & g.s. &  &  &  & stable &  \\
\hline
$^4\mathrm{He}(0^+)$ & 20.21 & $^3\mathrm{H}(\tfrac{1}{2}^+)-\mathrm{p}(\tfrac{1}{2}^+)$ & 0 & 0 & $^4\mathrm{He}\rightarrow {}^3\mathrm{H}+\mathrm{p}$(100\%) & $\tfrac{1}{2}$ \\
\hline
\multirow{2}{*}{$^4\mathrm{He}(0^-)$}
& \multirow{2}{*}{21.01}
& $^3\mathrm{H}(\tfrac{1}{2}^+)-\mathrm{p}(\tfrac{1}{2}^+)$
& 1 & 1
& $^4\mathrm{He}\rightarrow {}^3\mathrm{H}+\mathrm{p}(76.19\%)$
& $\tfrac{1}{2}$ \\
\cline{3-7}
& &
$^3\mathrm{He}(\tfrac{1}{2}^+)-\mathrm{n}(\tfrac{1}{2}^+)$
& 1 & 1
& $^4\mathrm{He}\rightarrow {}^3\mathrm{He}+\mathrm{n}(23.81\%)$
& $\tfrac{1}{2}$ \\
\hline

\multirow{2}{*}{$^4\mathrm{He}(2^-)$}
& \multirow{2}{*}{21.84}
& $^3\mathrm{H}(\tfrac{1}{2}^+)-\mathrm{p}(\tfrac{1}{2}^+)$
& 1 & 1
& $^4\mathrm{He}\rightarrow{}^3\mathrm{H}+\mathrm{p}(62.69\%)$
& $\tfrac{1}{2}-\tfrac{7}{20}P^2(1+3\cos{2\theta})$ \\
\cline{3-7}
& &
$^3\mathrm{He}(\tfrac{1}{2}^+)-\mathrm{n}(\tfrac{1}{2}^+)$
& 1 & 1
& $^4\mathrm{He}\rightarrow{}^3\mathrm{He}+\mathrm{n}(37.31\%)$
& $\tfrac{1}{2}-\tfrac{7}{20}P^2(1+3\cos{2\theta})$ \\
\hline

\multirow{2}{*}{$^4\mathrm{He}(2^-)$}
& \multirow{2}{*}{23.33}
& $^3\mathrm{H}(\tfrac{1}{2}^+)-\mathrm{p}(\tfrac{1}{2}^+)$
& 1 & 1
& $^4\mathrm{He}\rightarrow{}^3\mathrm{H}+\mathrm{p}(52.69\%)$
& $\tfrac{1}{2}-\tfrac{7}{20}P^2(1+3\cos{2\theta})$ \\
\cline{3-7}
& &
$^3\mathrm{He}(\tfrac{1}{2}^+)-\mathrm{n}(\tfrac{1}{2}^+)$
& 1 & 1
& $^4\mathrm{He}\rightarrow{}^3\mathrm{He}+\mathrm{n}(47.31\%)$
& $\tfrac{1}{2}-\tfrac{7}{20}P^2(1+3\cos{2\theta})$ \\
\hline

\multirow{2}{*}{$^4\mathrm{He}(1^-)$}
& \multirow{2}{*}{23.64}
& $^3\mathrm{H}(\tfrac{1}{2}^+)-\mathrm{p}(\tfrac{1}{2}^+)$ \textsuperscript{a}
& 1 & 1
& $^4\mathrm{He}\rightarrow{}^3\mathrm{H}+\mathrm{p}(55.48\%)$
& $\tfrac{1}{2}+\tfrac{1}{12}P^2(1+3\cos{2\theta})$ \\
\cline{3-7}
& &
$^3\mathrm{He}(\tfrac{1}{2}^+)-\mathrm{n}(\tfrac{1}{2}^+)$ \textsuperscript{a}
& 1 & 1
& $^4\mathrm{He}\rightarrow{}^3\mathrm{He}+\mathrm{n}(44.52\%)$
& $\tfrac{1}{2}+\tfrac{1}{12}P^2(1+3\cos{2\theta})$ \\
\hline

\multirow{3}{*}{$^4\mathrm{He}(1^-)$}
& \multirow{3}{*}{24.25}
& $^3\mathrm{H}(\tfrac{1}{2}^+)-\mathrm{p}(\tfrac{1}{2}^+)$ \textsuperscript{a}
& 1 & 1
& $^4\mathrm{He}\rightarrow{}^3\mathrm{H}+\mathrm{p}(50.49\%)$
& $\tfrac{1}{2}+\tfrac{1}{12}P^2(1+3\cos{2\theta})$ \\
\cline{3-7}
& &
$^3\mathrm{He}(\tfrac{1}{2}^+)-\mathrm{n}(\tfrac{1}{2}^+)$ \textsuperscript{a}
& 1 & 1
& $^4\mathrm{He}\rightarrow{}^3\mathrm{He}+\mathrm{n}(47.05\%)$ 
& $\tfrac{1}{2}+\tfrac{1}{12}P^2(1+3\cos{2\theta})$ \\
\cline{3-7}
& &
$\mathrm{d}(1^+)-\mathrm{d}(1^+)$
& 1 & 1
& $^4\mathrm{He}\rightarrow\mathrm{d}+\mathrm{d}(2.46\%)$
& $\tfrac{1}{2}+\tfrac{1}{12}P^2(1+3\cos{2\theta})$ \\
\hline

\multirow{2}{*}{$^4\mathrm{He}(0^-)$}
& \multirow{2}{*}{25.28}
& $^3\mathrm{H}(\tfrac{1}{2}^+)-\mathrm{p}(\tfrac{1}{2}^+)$
& 1 & 1
& $^4\mathrm{He}\rightarrow{}^3\mathrm{H}+\mathrm{p}(51.69\%)$
& $\tfrac{1}{2}$ \\
\cline{3-7}
& &
$^3\mathrm{He}(\tfrac{1}{2}^+)-\mathrm{n}(\tfrac{1}{2}^+)$
& 1 & 1
& $^4\mathrm{He}\rightarrow{}^3\mathrm{He}+\mathrm{n}(48.31\%)$
& $\tfrac{1}{2}$ \\
\hline

\multirow{2}{*}{$^4\mathrm{He}(1^-)$}
& \multirow{2}{*}{25.95}
& $^3\mathrm{H}(\tfrac{1}{2}^+)-\mathrm{p}(\tfrac{1}{2}^+)$ \textsuperscript{b}
& 1 & 0
& $^4\mathrm{He}\rightarrow{}^3\mathrm{H}+\mathrm{p}(51.50\%)$ 
& $\tfrac{1}{2}-\tfrac{1}{6}P^2(1+3\cos{2\theta})$ \\
\cline{3-7}
& &
$^3\mathrm{He}(\tfrac{1}{2}^+)-\mathrm{n}(\tfrac{1}{2}^+)$ \textsuperscript{b}
& 1 & 0
& $^4\mathrm{He}\rightarrow{}^3\mathrm{He}+\mathrm{n}(48.50\%)$  
& $\tfrac{1}{2}-\tfrac{1}{6}P^2(1+3\cos{2\theta})$ \\
\hline

$^4\mathrm{Li}(2^-)$ & g.s. & $^3\mathrm{He}(\tfrac{1}{2}^+)-\mathrm{p}(\tfrac{1}{2}^+)$ & 1 & 1 & $^4\mathrm{Li}\rightarrow {}^3\mathrm{He}+\mathrm{p}$(100\%) & $\tfrac{1}{2}-\tfrac{7}{20}P^2(1+3\cos{2\theta})$ \\
\hline
$^4\mathrm{Li}(1^-)$ & 0.32 & $^3\mathrm{He}(\tfrac{1}{2}^+)-\mathrm{p}(\tfrac{1}{2}^+)$ \textsuperscript{a}& 1 & 1 & $^4\mathrm{Li}\rightarrow {}^3\mathrm{He}+\mathrm{p}$(100\%) & $\tfrac{1}{2}+\tfrac{1}{12}P^2(1+3\cos{2\theta}) $ \\
\hline
$^4\mathrm{Li}(0^-)$ & 2.08 & $^3\mathrm{He}(\tfrac{1}{2}^+)-\mathrm{p}(\tfrac{1}{2}^+)$ & 1 & 1 & $^4\mathrm{Li}\rightarrow {}^3\mathrm{He}+\mathrm{p}$(100\%) & $\tfrac{1}{2}$ \\
\hline
$^4\mathrm{Li}(1^-)$ & 2.85 & $^3\mathrm{He}(\tfrac{1}{2}^+)-\mathrm{p}(\tfrac{1}{2}^+)$ \textsuperscript{b}& 1 & 0 & $^4\mathrm{Li}\rightarrow {}^3\mathrm{He}+\mathrm{p}$(100\%) & $\tfrac{1}{2}-\tfrac{1}{6}P^2(1+3\cos{2\theta}) $ \\
\hline
\end{tabular}}
\noindent\makebox[\textwidth][c]{%
    \ifdim\wd0>\textwidth
        \resizebox{\textwidth}{!}{\box0}%
    \else
        \box0%
    \fi
}
\caption{Normalized angular distributions of the selected light nuclei with mass number $A=4$ ~\cite{Tilley:1992zz}. The percentages in parentheses following the decay modes denote the corresponding branching ratios. The ground state (g.s.) energy of $^4\mathrm{H}$ lies 3.19~MeV above the $\mathrm{n}$+ $^3\mathrm{H}$ mass.  The ground state energy of $^{4}\mathrm{He}$ lies 19.814~MeV below the $^{3}\mathrm{H}$+$p$ threshold. The ground state energy of $^4\mathrm{Li}$ lies 4.07~MeV above the $^3\mathrm{He}$+$p$ mass. 
The superscripts indicate the dominant partial-wave contributions: (a) primarily $^3P_1$; (b) primarily $^1\mathrm{P}_1$. } 
\label{lightnuclei_A=4}
\end{table*}

\emph{Spin alignment of unstable nuclei with mass numbers $4\leq A\leq8$.}{\bf ---}
The calculated two-body decay angular distributions for selected light nuclei with mass number $4\leq A \leq 8$ are summarized in Tables~\ref{lightnuclei_A=4}--\ref{lightnuclei_A=8}.  
For the decay channels, we focus on decays into the ground states of the daughter nuclei, which are generally favored by the larger available phase space. When more than one value of the relative orbital angular momentum $L$ is allowed, we retain only the dominant partial wave, subject to angular-momentum conservation, parity conservation, and, where applicable, the exchange symmetry of identical particles. Contributions from other allowed partial waves are neglected in the present calculation.

\begin{table*}[t]
\centering
\small
\setlength{\tabcolsep}{3pt}
\renewcommand{\arraystretch}{1.18}
\setbox0=\hbox{%
\begin{tabular}{|c|c|c|c|c|c|c|}
\hline
$J^\pi$ & $E$ (MeV) & structure & $L$ & $S$ & decay mode & $\tfrac{dN}{\sin\theta\,d\theta}$ \\
\hline
$^5\mathrm{He}(\tfrac{3}{2}^-)$ & g.s. & $^4\mathrm{He}(0^+)-\mathrm{n}(\tfrac{1}{2}^+)$ & 1 & $\tfrac{1}{2}$ & $^5\mathrm{He}\rightarrow {}^4\mathrm{He}+\mathrm{n}$(100\%) & $\tfrac{1}{2}-\tfrac{1}{4}P^2(1+3\cos{2\theta})$ \\
\hline
$^5\mathrm{He}(\tfrac{1}{2}^-)$ & 1.27 & $^4\mathrm{He}(0^+)-\mathrm{n}(\tfrac{1}{2}^+)$ & 1 & $\tfrac{1}{2}$ & $^5\mathrm{He}\rightarrow {}^4\mathrm{He}+\mathrm{n}$(100\%) & $\tfrac{1}{2} $ \\
\hline
\multirow{2}{*}{$^5\mathrm{He}(\tfrac{3}{2}^+)$}
 & \multirow{2}{*}{16.84 }& $^4\mathrm{He}(0^+)-\mathrm{n}(\tfrac{1}{2}^+)$ & 2 & $\tfrac{1}{2}$ & $^5\mathrm{He}\rightarrow {}^4\mathrm{He}+\mathrm{n}(61.54\%)$ & $\tfrac{1}{2}-\tfrac{1}{4}P^2(1+3\cos{2\theta})$ \\
\cline{3-7}
 &  & $^3\mathrm{H}(\tfrac{1}{2}^+)-\mathrm{d}(1^+)$ \textsuperscript{a} & 0 & $\tfrac{3}{2}$ & $^5\mathrm{He}\rightarrow {}^3\mathrm{H}+\mathrm{d}(38.46\%)$ & $\tfrac{1}{2}$ \\
\hline

\multirow{2}{*}{$^{5}\mathrm{He}(\frac52^+)$}
& \multirow{2}{*}{19.14}
& $^{4}\mathrm{He}(0^+)-n(\frac12^+)$
& 2 & $\frac12$
& $^{5}\mathrm{He}\to{}^{4}\mathrm{He}+n(0.18\%)$
& $\frac12-\frac23P^2(1+3\cos2\theta)$ \\
\cline{3-7}
&
& $^{3}\mathrm{H}(\frac12^+)-\mathrm{d}(1^+) \textsuperscript{b}$
& 2 & $\frac32$
& $^{5}\mathrm{He}\to{}^{3}\mathrm{H}+\mathrm{d}(99.82\%)$
& $\frac12-\frac5{21}P^2(1+3\cos2\theta)$ \\

\hline

\multirow{2}{*}{$^{5}\mathrm{He}(\frac32^+)$}
& \multirow{2}{*}{19.26}
& $^{4}\mathrm{He}(0^+)-n(\frac12^+)$
& 2 & $\frac12$
& $^{5}\mathrm{He}\to{}^{4}\mathrm{He}+n(0.76\%)$
& $\frac12-\frac14P^2(1+3\cos2\theta)$ \\
\cline{3-7}
&
& $^{3}\mathrm{H}(\frac12^+)-\mathrm{d}(1^+)$ \textsuperscript{b}
& 2 & $\frac32$
& $^{5}\mathrm{He}\to{}^{3}\mathrm{H}+\mathrm{d}(99.24\%)$
& $\frac12$ \\

\hline

\multirow{2}{*}{$^{5}\mathrm{He}(\frac72^+)$}
& \multirow{2}{*}{19.31}
& $^{4}\mathrm{He}(0^+)-n(\frac12^+)$
& 4 & $\frac12$
& $^{5}\mathrm{He}\to{}^{4}\mathrm{He}+n(2.33\%)$
& $\frac12-\frac54P^2(1+3\cos2\theta)$ \\
\cline{3-7}
&
& $^{3}\mathrm{H}(\frac12^+)-\mathrm{d}(1^+)$ \textsuperscript{b}
& 2 & $\frac32$
& $^{5}\mathrm{He}\to{}^{3}\mathrm{H}+\mathrm{d}(97.67\%)$
& $\frac12-\frac{15}{14}P^2(1+3\cos2\theta)$ \\
\hline
$^5\mathrm{Li}(\tfrac{3}{2}^-)$ & g.s. & $^4\mathrm{He}(0^+)-\mathrm{p}(\tfrac{1}{2}^+)$ & 1 & $\tfrac{1}{2}$ & $^5\mathrm{Li} \rightarrow {}^4\mathrm{He}+\mathrm{p}$(100\%) & $\tfrac{1}{2}-\tfrac{1}{4}P^2(1+3\cos{2\theta})$ \\
\hline
$^5\mathrm{Li}(\tfrac{1}{2}^-)$ & 1.49 & $^4\mathrm{He}(0^+)-\mathrm{p}(\tfrac{1}{2}^+)$ & 1 & $\tfrac{1}{2}$ & $^5\mathrm{Li} \rightarrow {}^4\mathrm{He}+\mathrm{p}$(100\%) & $\tfrac{1}{2} $ \\
\hline
\multirow{2}{*}{$^5\mathrm{Li}(\tfrac{3}{2}^+)$}
 & \multirow{2}{*}{16.87} & $^4\mathrm{He}(0^+)-\mathrm{p}(\tfrac{1}{2}^+)$ & 2 & $\tfrac{1}{2}$ & $^5\mathrm{Li} \rightarrow {}^4\mathrm{He}+\mathrm{p}(29.10\%)$ & $\tfrac{1}{2}-\tfrac{1}{4}P^2(1+3\cos{2\theta}) $ \\
 \cline{3-7}
 & & $^{3}\mathrm{He}(\frac12^+)-\mathrm{d}(1^+)$ \textsuperscript{c} & 0 & $\tfrac{3}{2}$ & $^{5}\mathrm{Li}\to{}^{3}\mathrm{He}+\mathrm{d}(70.90\%)$
& $\frac12$ \\
\hline
\multirow{2}{*}{$^{5}\mathrm{Li}(\frac32^-)$}
& \multirow{2}{*}{19.28}
& $^{4}\mathrm{He}(0^+)-p(\frac12^+)$
& 1 & $\frac12$
& $^{5}\mathrm{Li}\to{}^{4}\mathrm{He}+p(2.44\%)$
& $\frac12-\frac14P^2(1+3\cos2\theta)$ \\
\cline{3-7}
&
& $^{3}\mathrm{He}(\frac12^+)-\mathrm{d}(1^+)$\textsuperscript{d}
& 1 & $\frac12$
& $^{5}\mathrm{Li}\to{}^{3}\mathrm{He}+\mathrm{d}(97.56\%)$
& $\frac12-\frac14P^2(1+3\cos2\theta)$ \\

\hline
\multirow{2}{*}{$^{5}\mathrm{Li}(\frac72^+)$}
& \multirow{2}{*}{19.45}
& $^{4}\mathrm{He}(0^+)-p(\frac12^+)$
& 4 & $\frac12$
& $^{5}\mathrm{Li}\to{}^{4}\mathrm{He}+p(2.15\%)$
& $\frac12-\frac54P^2(1+3\cos2\theta)$ \\
\cline{3-7}
&
& $^{3}\mathrm{He}(\frac12^+)-\mathrm{d}(1^+)$\textsuperscript{b}
& 2 & $\frac32$
& $^{5}\mathrm{Li}\to{}^{3}\mathrm{He}+\mathrm{d}(97.85\%)$
& $\frac12-\frac{15}{14}P^2(1+3\cos2\theta)$ \\

\hline
\multirow{2}{*}{$^{5}\mathrm{Li}(\frac52^+)$}
& \multirow{2}{*}{19.71}
& $^{4}\mathrm{He}(0^+)-p(\frac12^+)$
& 2 & $\frac12$
& $^{5}\mathrm{Li}\to{}^{4}\mathrm{He}+p(0.54\%)$
& $\frac12-\frac23P^2(1+3\cos2\theta)$ \\
\cline{3-7}
&
& $^{3}\mathrm{He}(\frac12^+)-\mathrm{d}(1^+)$\textsuperscript{b}
& 2 & $\frac32$
& $^{5}\mathrm{Li}\to{}^{3}\mathrm{He}+\mathrm{d}(99.46\%)$
& $\frac12-\frac5{21}P^2(1+3\cos2\theta)$ \\
\hline
\end{tabular}}
\noindent\makebox[\textwidth][c]{%
    \ifdim\wd0>\textwidth
        \resizebox{\textwidth}{!}{\box0}%
    \else
        \box0%
    \fi
}
\caption{Normalized angular distributions of the selected light nuclei with mass number $A=5$~\cite{Vovchenko:2020dmv,Tilley:2002vg}. The percentages in parentheses denote the normalized
relative partial-width fractions of the listed decay
channels, obtained by normalizing their partial widths
to their sum for each parent state~\cite{Vovchenko:2020dmv, Tilley:2002vg}. The ground states of $^{5}\mathrm{He}$ and
$^{5}\mathrm{Li}$ lie 0.798 and 1.69 MeV above the
$^{4}\mathrm{He}+n$ and $^{4}\mathrm{He}+p$ thresholds,
respectively~\cite{Tilley:2002vg}. The superscripts indicate the dominant partial-wave
contributions in the deuteron channels: (a) Entirely $^4S$; (b) Primarily $^4D$; (c) Primarily $^4S$; (d) Primarily $^2P$~\cite{Tilley:2002vg}. }
\label{lightnuclei_A=5}
\end{table*}

\begin{table*}[t]
\centering
\small
\setlength{\tabcolsep}{3pt}
\renewcommand{\arraystretch}{1.18}
\setbox0=\hbox{%
\begin{tabular}{|c|c|c|c|c|c|c|}
\hline
$J^\pi$ & E (MeV) & channel & $L$ & $S$ & decay mode & $\tfrac{dN}{\sin\theta\,d\theta}$ \\
\hline
$^6\mathrm{Li}(1^+)$ & g.s. &  &  &  & stable &  \\
\hline
$^6\mathrm{Li}(3^+)$ & $2.186\pm 0.002$ & $^4\mathrm{He}(0^+)-{}^2\mathrm{H}(1^+)$ & 2 & 1 & $^6\mathrm{Li}\rightarrow {}^4\mathrm{He} + {}^2\mathrm{H}$($\simeq$100\%) & $\tfrac{1}{2}-\tfrac{6}{7}P^2(1+3\cos2\theta)$ \\
\hline
$^6\mathrm{Li}(2^+)$ & $4.312\pm 0.022$ & $^4\mathrm{He}(0^+)-{}^2\mathrm{H}(1^+)$ & 2 & 1 & $^6\mathrm{Li}\rightarrow {}^4\mathrm{He} + {}^2\mathrm{H}$(96.7\%) & $\tfrac{1}{2}-\tfrac{1}{4}P^2(1+3\cos2\theta)$ \\
\hline
$^{6}\mathrm{Li}(1^+)$
& $5.65\pm0.05$
& $^{4}\mathrm{He}(0^+)-{}^{2}\mathrm{H}(1^+)$\textsuperscript{a}
& 2 & 1
& $^{6}\mathrm{Li}\to{}^{4}\mathrm{He}+{}^{2}\mathrm{H}$(74\%)
& $\frac12-\frac{1}{12}P^2(1+3\cos2\theta)$ \\
\hline
$^6\mathrm{Be}(0^+)$ & g.s. &  &  &  & $^6\mathrm{Be}\rightarrow {}^4\mathrm{He}+\mathrm{p}+\mathrm{p}$ &  \\
\hline
$^6\mathrm{Be}(4^-)$ & 23 & $^3\mathrm{He}(\tfrac{1}{2}^+)-{}^3\mathrm{He}(\tfrac{1}{2}^+)$ & 3 & 1 & $^6\mathrm{Be}\rightarrow {}^3\mathrm{He}+{}^3\mathrm{He}$ & $\tfrac{1}{2}-\tfrac{55}{36}P^2(1+3\cos2\theta)$ \\
\hline
$^6\mathrm{Be}(2^-)$ & 26 & $^3\mathrm{He}(\tfrac{1}{2}^+)-{}^3\mathrm{He}(\tfrac{1}{2}^+)$ & 3 & 1 & $^6\mathrm{Be}\rightarrow {}^3\mathrm{He}+{}^3\mathrm{He}$ & $\tfrac{1}{2}-\tfrac{2}{5}P^2(1+3\cos2\theta)$ \\
\hline
$^6\mathrm{Be}(3^-)$ & 27 & $^3\mathrm{He}(\tfrac{1}{2}^+)-{}^3\mathrm{He}(\tfrac{1}{2}^+)$ & 3 & 1 & $^6\mathrm{Be}\rightarrow {}^3\mathrm{He}+{}^3\mathrm{He}$ & $\tfrac{1}{2}-\tfrac{3}{4}P^2(1+3\cos2\theta)$ \\
\hline
\end{tabular}}
\noindent\makebox[\textwidth][c]{%
    \ifdim\wd0>\textwidth
        \resizebox{\textwidth}{!}{\box0}%
    \else
        \box0%
    \fi
}
\caption{Normalized angular distributions through order $O(P^2)$ for the selected light nuclei with mass number $A=6$~\cite{Tilley:2002vg}. The percentages in parentheses following the decay modes denote the corresponding branching fractions~\cite{Tilley:2002vg, Zhu:1995zz}. The ground state of $^6\mathrm{Li}$ lies 1.474 MeV below
the $^4\mathrm{He}+d$ breakup threshold, whereas
that of $^6\mathrm{Be}$ lies approximately 1.37 MeV
above the $^4\mathrm{He}+p+p$ threshold.
The superscript indicates the dominant partial-wave
contributions:
(a) Primarily $^3D_1$~\cite{Tilley:2002vg}.}
\label{lightnuclei_A=6}
\end{table*}

\begin{table*}[t]
\centering
\small
\setlength{\tabcolsep}{3pt}
\renewcommand{\arraystretch}{1.18}
\setbox0=\hbox{%
\begin{tabular}{|c|c|c|c|c|c|c|}
\hline
$J^\pi$ & $E_x$ (MeV) & channel & $L$ & $S$ & decay mode & $\tfrac{dN}{\sin\theta\,d\theta}$ \\
\hline
$^7\mathrm{He}(\tfrac{3}{2}^-)$ & g.s. & $^6\mathrm{He}(0^+)-\mathrm{n}(\tfrac{1}{2}^+)$ & 1 & $\tfrac{1}{2}$ & $^7\mathrm{He}\rightarrow {}^6\mathrm{He}+\mathrm{n}$(100\%) & $\tfrac{1}{2}-\tfrac{1}{4}P^2(1+3\cos2\theta)$ \\
\hline
$^7\mathrm{He}(\tfrac{5}{2}^-)^{\dagger}$ & $2.92\pm 0.09$ & $^6\mathrm{He}(0^+)-\mathrm{n}(\tfrac{1}{2}^+)$ & 3 & $\tfrac{1}{2}$ & $^7\mathrm{He}\rightarrow {}^6\mathrm{He}+\mathrm{n}$ & $\tfrac{1}{2}-\tfrac{2}{3}P^2(1+3\cos2\theta)$ \\
\hline
$^7\mathrm{Li}(\tfrac{3}{2}^-)$ & g.s. &  &  &  & stable &  \\
\hline
$^7\mathrm{Li}(\tfrac{7}{2}^-)$ & 4.652 & $^4\mathrm{He}(0^+)-{}^3\mathrm{H}(\tfrac{1}{2}^+)$ & 3 & $\tfrac{1}{2}$ & $^7\mathrm{Li}\rightarrow {}^4\mathrm{He}+{}^3\mathrm{H}$($\simeq$100\%) & $\tfrac{1}{2}-\tfrac{5}{4}P^2(1+3\cos(2\theta))$ \\
\hline
$^7\mathrm{Li}(\tfrac{5}{2}^-)$ & 6.604 & $^4\mathrm{He}(0^+)-{}^3\mathrm{H}(\tfrac{1}{2}^+)$ & 3 & $\tfrac{1}{2}$ & $^7\mathrm{Li}\rightarrow {}^4\mathrm{He}+{}^3\mathrm{H}$($\simeq$100\%) & $\tfrac{1}{2}-\tfrac{2}{3}P^2(1+3\cos(2\theta))$ \\
\hline
$^7\mathrm{Be}(\tfrac{3}{2}^-)$ & g.s. &  &  &  & $\epsilon$-capture &  \\
\hline
$^7\mathrm{Be}(\tfrac{7}{2}^-)$ & $4.57\pm 0.050$ & $^4\mathrm{He}(0^+)-{}^3\mathrm{He}(\tfrac{1}{2}^+)$ & 3 & $\tfrac{1}{2}$ & $^7\mathrm{Be}\rightarrow {}^4\mathrm{He}+{}^3\mathrm{He}$($\simeq$100\%) & $\tfrac{1}{2}-\tfrac{5}{4}P^2(1+3\cos(2\theta))$ \\
\hline
$^7\mathrm{Be}(\tfrac{5}{2}^-)$ & $6.73\pm 0.100$ & $^4\mathrm{He}(0^+)-{}^3\mathrm{He}(\tfrac{1}{2}^+)$ & 3 & $\tfrac{1}{2}$ & $^7\mathrm{Be}\rightarrow {}^4\mathrm{He}+{}^3\mathrm{He}$ & $\tfrac{1}{2}-\tfrac{2}{3}P^2(1+3\cos(2\theta))$ \\
\hline
\end{tabular}}
\noindent\makebox[\textwidth][c]{%
    \ifdim\wd0>\textwidth
        \resizebox{\textwidth}{!}{\box0}%
    \else
        \box0%
    \fi
}
\caption{Normalized angular distributions of the selected light nuclei with mass number $A=7$~\cite{Tilley:2002vg}. The percentages in parentheses following the decay modes denote the corresponding branching fractions~\cite{Tilley:2002vg,  Kondev:2021lzi, LinaresFernandez:2023pdn}. The ground state of $^7\mathrm{He}$ lies approximately
0.44 MeV above the $^6\mathrm{He}+n$ threshold, whereas
the ground states of $^7\mathrm{Li}$ and $^7\mathrm{Be}$
lie 2.467 and 1.587 MeV below the
$^4\mathrm{He}+{}^3\mathrm{H}$ and
$^4\mathrm{He}+{}^3\mathrm{He}$ thresholds, respectively~\cite{Tilley:2002vg}.
The dagger denotes a tentative spin-parity assignment
in the adopted evaluation~\cite{Tilley:2002vg}. }
\label{lightnuclei_A=7}
\end{table*}

\begin{table*}[t]
\centering
\small
\setlength{\tabcolsep}{3pt}
\renewcommand{\arraystretch}{1.18}
\setbox0=\hbox{%
\begin{tabular}{|c|c|c|c|c|c|c|}
\hline
$J^\pi$ & $E_x$ (MeV) & channel & $L$ & $S$ & decay mode & $\tfrac{dN}{\sin\theta\,d\theta}$ \\
\hline
$^8\mathrm{Li}(2^+)$ & g.s. &  &  &  & $\beta^-$ & \\
\hline
$^8\mathrm{Li}(3^+)$ & $2.255\pm 0.003$ & $^7\mathrm{Li}(\tfrac{3}{2}^-)-\mathrm{n}(\tfrac{1}{2}^+)$ & 1 & 2 & $^8\mathrm{Li} \rightarrow {}^7\mathrm{Li}+\mathrm{n}$(100\%) & $\tfrac{1}{2}-\tfrac{3}{5}P^2(1+3\cos2\theta)$ \\
\hline
\multirow{2}{*}{$^8\mathrm{Li}(1^+)$}
& \multirow{2}{*}{$3.21$}
& \multirow{2}{*}{$^7\mathrm{Li}(\tfrac32^-)-\mathrm{n}(\tfrac12^+)$}
& 1 & 2
& \multirow{2}{*}{$^8\mathrm{Li}\rightarrow{}^7\mathrm{Li}+\mathrm{n}$}
& $\tfrac12-\tfrac{1}{60}P^2(1+3\cos2\theta)$ \\
\cline{4-5}\cline{7-7}
& & &
1 & 1
&
& $\tfrac12+\tfrac{1}{12}P^2(1+3\cos2\theta)$ \\
\hline

\multirow{2}{*}{$^8\mathrm{Li}(4^+)$}
& \multirow{2}{*}{$6.53\pm0.020$}
& \multirow{2}{*}{$^7\mathrm{Li}(\tfrac32^-)-\mathrm{n}(\tfrac12^+)$}
& 3 & 1
& \multirow{2}{*}{$^8\mathrm{Li}\rightarrow{}^7\mathrm{Li}+\mathrm{n}$}
& $\tfrac12-\tfrac{55}{36}P^2(1+3\cos2\theta)$ \\
\cline{4-5}\cline{7-7}
& & &
3 & 2
&
& $\tfrac12-\tfrac{11}{12}P^2(1+3\cos2\theta)$ \\
\hline
$^8\mathrm{Be}(0^+)$ & g.s. & $^4\mathrm{He}(0^+)-{}^4\mathrm{He}(0^+)$ & 0 & 0 & $^8\mathrm{Be} \rightarrow {}^4\mathrm{He}+{}^4\mathrm{He}$(100\%) & $\tfrac{1}{2}$ \\
\hline
$^8\mathrm{Be}(2^+)$ & $3.03\pm 0.010$ & $^4\mathrm{He}(0^+)-{}^4\mathrm{He}(0^+)$ & 2 & 0 & $^8\mathrm{Be} \rightarrow {}^4\mathrm{He}+{}^4\mathrm{He}$($\simeq$100\%) & $\tfrac{1}{2}-\tfrac{1}{2}P^2(1+3\cos2\theta)$ \\
\hline
$^8\mathrm{Be}(4^+)$ & $11.35\pm 0.150$ & $^4\mathrm{He}(0^+)-{}^4\mathrm{He}(0^+)$ & 4 & 0 & $^8\mathrm{Be} \rightarrow {}^4\mathrm{He}+{}^4\mathrm{He}$($\simeq$100\%) & $\tfrac{1}{2}-\tfrac{5}{3}P^2(1+3\cos2\theta)$ \\
\hline
 
$^8\mathrm{Be}(2^+)$ & $16.626\pm0.003$
& $^4\mathrm{He}(0^+)-{}^4\mathrm{He}(0^+)$
& 2 & 0
& $^8\mathrm{Be}\rightarrow{}^4\mathrm{He}+{}^4\mathrm{He}$($\simeq$100\%)
& $\tfrac12-\tfrac12 P^2(1+3\cos2\theta)$ \\
\hline

$^8\mathrm{Be}(2^+)$ & $16.922\pm0.003$
& $^4\mathrm{He}(0^+)-{}^4\mathrm{He}(0^+)$
& 2 & 0
& $^8\mathrm{Be}\rightarrow{}^4\mathrm{He}+{}^4\mathrm{He}$($\simeq$100\%)
& $\tfrac12-\tfrac12 P^2(1+3\cos2\theta)$ \\
\hline
$^8\mathrm{B}(2^+)$ & g.s. &  &  &  & $\beta^+$ &  \\
\hline
\multirow{2}{*}{$^8\mathrm{B}(1^+)$}
& \multirow{2}{*}{$0.7695\pm0.0025$}
& \multirow{2}{*}{$^7\mathrm{Be}(\tfrac32^-)-\mathrm{p}(\tfrac12^+)$}
& 1 & 2
& \multirow{2}{*}{$^8\mathrm{B}\rightarrow{}^7\mathrm{Be}+\mathrm{p}$(98.9$\pm$1.8\%)}
& $\tfrac12-\tfrac{1}{60}P^2(1+3\cos2\theta)$ \\
\cline{4-5}\cline{7-7}
& & &
1 & 1
&
& $\tfrac12+\tfrac{1}{12}P^2(1+3\cos2\theta)$ \\
\hline
\end{tabular}}
\noindent\makebox[\textwidth][c]{%
    \ifdim\wd0>\textwidth
        \resizebox{\textwidth}{!}{\box0}%
    \else
        \box0%
    \fi
}
\caption{Normalized angular distributions of the selected light nuclei with mass number $A=8$~\cite{Tilley:2004zz}. The percentages in parentheses following the decay modes denote the corresponding branching fractions~\cite{Tilley:2004zz, Brown:2017qjc}. The ground states of $^8\mathrm{Li}$ and $^8\mathrm{B}$
lie 2.032 and 0.138 MeV below the
$^7\mathrm{Li}+n$ and $^7\mathrm{Be}+p$ thresholds,
respectively, whereas the ground state of $^8\mathrm{Be}$
lies approximately 0.092 MeV above the
$\alpha+\alpha$ threshold~\cite{Tilley:2004zz}.}
\label{lightnuclei_A=8}
\end{table*}

For $A=4$, the decay channels of the selected  ${}^{4}\mathrm H$  and ${}^{4}\mathrm{He}$ states are listed in Table~\ref{lightnuclei_A=4}.   For the states of $^{4}\mathrm{H}$, $^{4}\mathrm{He}$, and $^{4}\mathrm{Li}$ with spin-parity $2^-$, both ${}^3P_2$ and ${}^3F_2$ partial waves are allowed. We retain only the ${}^3P_2$ wave and neglect the ${}^3F_2$ wave. In addition, for the \(^{4}\mathrm{He}(1^-)\) state at $E=24.25$ MeV, the exchange symmetry of the two identical deuterons is taken into account in the $d+d$ decay channel, which requires \(L=S=1\). Given the relatively rich excitation spectrum of $^{4}\mathrm{He}$, we present the decay angular distributions for only the first few
representative excited states. For ${}^{4}\mathrm{Li}$, its spin alignment was studied in our previous paper~\cite{Zheng:2025ngn}, assuming that $^4\mathrm{Li}$ is formed through the coalescence of polarized nucleons at kinetic freeze-out. Setting the nucleon spin polarization $P_N$ and the orbital polarization parameter $P_{L}$ in Ref.~\cite{Zheng:2025ngn} equal to $P=\omega/(2T)$, one can find the results in Table I of Ref.~\cite{Zheng:2025ngn} reproduce the same angular distributions obtained here. If we further assume that the relative yields of the
four states of $^4\mathrm{Li}$ can be approximated by their spin degeneracies, i.e., $5:3:1:3$, the averaged angular distribution of the decay particle is given by
\begin{equation}
W(\theta)
=\frac{1}{2}\left[
1-\frac{2}{3}P^2(3\cos^2\theta-1)
\right],
\end{equation}
which is identical to that in Ref.~\cite{Zheng:2025ngn}.

As shown in Table~\ref{lightnuclei_A=5}, ${}^{5}\mathrm{He}$ and ${}^{5}\mathrm{Li}$ exhibit two representative classes of two-body decay channels: $\alpha+n(p)$ and $t+d$ (${}^{3}\mathrm{He}+d$), respectively. For the deuteron-emission channels, where multiple $LS$ couplings are allowed, we adopt the dominant partial-wave contributions identified in the evaluated $R$-matrix analyses~\cite{Tilley:2002vg}. For the $J^\pi=1/2^-$ states of ${}^{5}\mathrm{He}$ and ${}^{5}\mathrm{Li}$, the absence of rank-two spin alignment leads to isotropic decay angular distributions. The $L=0$ channels, including ${}^{5}\mathrm{He}(3/2^+)\rightarrow t+d$ at 16.84 MeV and ${}^{5}\mathrm{Li}(3/2^+)\rightarrow{}^{3}\mathrm{He}+d$ at 16.87 MeV, are also isotropic because the dominant $S$-wave contribution is independent of the emission direction. Interestingly, the ${}^{5}\mathrm{He}(3/2^+)$ state at 19.26 MeV also exhibits an exactly isotropic distribution for its dominant ${}^{4}D_{3/2}$ decay channel, despite the possibility of nonzero spin alignment in the parent nucleus. This provides another example of the channel dependence of the sensitivity to spin alignment.

The decay angular distributions of ${}^{6}\mathrm{Li}$ and ${}^{6}\mathrm{Be}$ are presented in Table~\ref{lightnuclei_A=6}~\cite{Tilley:2002vg}. For ${}^{6}\mathrm{Li}$, we consider three representative low-lying excited states with $J^\pi=3^+,2^+,1^+$. These states share the same $L=2$ and $S=1$ configurations, but their different total angular momenta lead to different anisotropy strengths at the same thermal polarization parameter $P=\omega/(2T)$. Such differences may provide a means of distinguishing their spin assignments through measurements of the decay angular distributions. The three high-lying ${}^{6}\mathrm{Be}$ resonances considered here have relatively large widths, making their individual contributions difficult to resolve experimentally~\cite{Tilley:2002vg}. We nevertheless calculate their decay distributions separately, using the tentative spin-parity assignments $J^\pi=4^-,2^-,3^-$. Because the two identical daughter ${}^{3}\mathrm{He}$ nuclei are spin-1/2 fermions, exchange antisymmetry, together with parity conservation, requires odd $L$ and $S=1$ for these channels. For the $J^\pi=3^-$ state, angular-momentum conservation uniquely fixes $L=3$. For the $J^\pi=4^-$ and $2^-$ states, we adopt the ${}^{3}F_4$ and ${}^{3}F_2$ partial waves, respectively, following the $R$-matrix analysis of polarized ${}^{3}\mathrm{He}+{}^{3}\mathrm{He}$ elastic scattering~\cite{Tilley:2002vg}.

The nuclei ${}^{7}\mathrm{Li}$ and ${}^{7}\mathrm{Be}$ have relatively rich excitation spectra. We therefore restrict the analysis in Table~\ref{lightnuclei_A=7} to selected low-lying states for which the $L$ and $S$ values are uniquely determined in the considered two-body decay channels~\cite{Tilley:2002vg}. Each channel couples a spin-zero daughter nucleus to a spin-1/2 particle and thus has channel spin $S=1/2$. The corresponding mirror states of ${}^{7}\mathrm{Li}$ and ${}^{7}\mathrm{Be}$, when they have the same $J^\pi$, consequently share identical $(J,L,S)$ configurations and yield identical normalized angular distributions at the same polarization parameter $P$.

Finally, Table~\ref{lightnuclei_A=8} presents the decay angular distributions for selected states of ${}^{8}\mathrm{Li}$, ${}^{8}\mathrm{Be}$, and ${}^{8}\mathrm{B}$~\cite{Tilley:2004zz}. For the ${}^{8}\mathrm{Li}(3^+)$ state at 2.255 MeV, the ${}^{8}\mathrm{Li}(1^+)$ state at 3.21 MeV, and the ${}^{8}\mathrm{B}(1^+)$ state at 0.7695 MeV, we adopt the dominant $P$-wave contribution with $L=1$, based on the available experimental and theoretical analyses~\cite{Tilley:2004zz, Navratil:2010jn, yang2022breakup}. For the ${}^{8}\mathrm{Li}(1^+)$ state at 3.21 MeV, the ${}^{8}\mathrm{Li}(4^+)$ state at 6.53 MeV, and the ${}^{8}\mathrm{B}(1^+)$ state at 0.7695 MeV, both $S=1$ and $S=2$ are allowed. We therefore present the angular distributions for the two channel-spin components separately. After summing over the unobserved spin projections of the daughter particles, the orthogonality of the Clebsch--Gordan coefficients eliminates interference between different values of $S$. The total angular distribution can thus be obtained as an incoherent weighted sum of the individual contributions, provided that their relative weights are known. For the decay ${}^{8}\mathrm{Be}\rightarrow\alpha+\alpha$, the two daughter particles are identical spin-zero bosons. Consequently, $S=0$ and $L=J$, with even $L$ required by exchange symmetry. These constraints strongly restrict the possible angular-momentum configurations of this decay channel.\\

\emph{Summary.}{\bf ---}
In this work, we have systematically investigated the global spin alignment of unstable light nuclei with mass numbers $4\leq A\leq 8$ through their two-body strong decays. Based on the Fano statistical-tensor formalism, we derive a general expression for the angular distribution of daughter particles in terms of Legendre polynomials, establishing an explicit connection between the decay angular distribution and the spin alignment of the parent nucleus. By constructing the spin density matrix within the framework of local thermal equilibrium in a vortical fluid, we further obtain an analytical expression for the polar-angle distribution in the  limit of small polarization. In particular, the leading anisotropic contribution is proportional to $P^2=(\omega/(2T))^2$, with a coefficient determined by the angular momentum quantum numbers $J$, $L$, and $S$ of the parent nucleus and the decay channel. The sign of this coefficient determines whether the daughter particles are preferentially emitted along or perpendicular to the vorticity direction.

Applying this framework to selected nuclear states with ($4\leq A\leq 8$), we obtain systematic results for their decay angular distributions, taking into account the dominant decay channels and partial-wave configurations. Our results reveal that the magnitude and even the presence of angular anisotropy depend sensitively on the spin-parity of the parent nucleus and the angular momentum coupling in its decay. In particular, certain states exhibit isotropic decay distributions despite potentially possessing nonzero spin alignment, demonstrating that the sensitivity to spin alignment is intrinsically channel dependent. These predictions establish a theoretical basis for extracting the global spin alignment of unstable nuclei through measurements of their decay products in   ongoing and upcoming experiments at RHIC, LHC,  the Nuclotron-Based Ion Collider Facility~\cite{Kekelidze:2016hhw}, the Facility for Antiproton and Ion
Research~\cite{Durante:2019hzd}, and  the High Intensity Heavy-Ion Accelerator Facility~\cite{Zhou:2022pxl,Bai:2026syt}.  

Our results rely on two approximations: each channel is represented by a single dominant $LS$ partial wave, and the parent spin density matrix is taken in local thermal equilibrium. Additional partial waves of comparable strength can change or cancel the predicted anisotropy. Spin correlations among nucleons are also omitted from the density matrix.  Such correlations may significantly affect nuclear spin alignment, as has been suggested for the  $\phi$  meson~\cite{Sheng:2025puj, Lv:2024uev, Chen:2024hki, Tang:2025oav, STAR:2025njp}. A more realistic treatment of these effects, together with a systematic inclusion of partial-wave contributions, will be important for future investigations. \\

{\it Acknowledgments.--}
Z. Y. Sun thanks helpful discussions with Yun-Peng Zheng.
This work was supported in part by the National Key R\&D Project of China under Grant No. 2024YFA1612500, the National Natural Science Foundation of China under contract Nos. 12422509, 12375121, and 12547102. The computations in this research were performed using the CFFF platform of Fudan University.

\newpage

\begin{widetext}
\appendix
\section{General expansion of two-body decay in terms of spherical harmonics}
\label{Apendix_A}
\renewcommand{\theequation}{A.\arabic{equation}}
\setcounter{equation}{0}
For a pure decay channel $J\rightarrow L\otimes S$, 
according to Eq.~\eqref{eq:Angular distribution}, the normalized angular distribution is
\begin{equation}
\mathcal W(\theta,\phi)
=\sum_{M,M^{\prime}}\rho_{MM^{\prime}}\sum_{m_L,m_S,m_L^{\prime}}
\langle L m_L,Sm_S|JM\rangle\langle JM^\prime|Lm_L^\prime,Sm_S\rangle Y_{Lm_L}(\theta,\phi)Y^{*}_{Lm_L^\prime}(\theta,\phi)
\label{eq:Wsimplified}
\end{equation}
where $\rho_{MM'}=\langle JM|\hat{\rho}|JM'\rangle$
denotes the matrix elements of the normalized
parent spin density matrix. The normalization of Equation~\eqref{eq:Wsimplified} can be easily seen because $\int d\Omega \,Y_{Lm_L}(\theta,\phi)Y^{*}_{Lm_L^\prime}(\theta,\phi)=\delta_{m_L,m_L^\prime}$ and $\sum_{m_L,m_S}|\cg{L}{m_L}{S}{m_S}{J}{M}|^2=1$ for each $M$. Using the spherical-harmonic product theorem (Clebsch--Gordan series)~\cite{Varshalovich:1988ifq}
\begin{align}
Y_{l_1m_1}(\Omega)Y_{l_2m_2}(\Omega)
={}&\sum_{\ell =|l_1-l_2|}^{l_1+l_2} \sum_{\mu=-\ell}^{\ell}
\sqrt{\frac{(2l_1+1)(2l_2+1)}{4\pi(2\ell+1)}}
\cg{l_1}{0}{l_2}{0}{\ell}{0}
\cg{l_1}{m_1}{l_2}{m_2}{\ell}{\mu}
Y_{\ell\mu}(\Omega),
\label{eq:gaunt}
\end{align}
one can expand
\begin{align}
Y_{Lm_L}(\theta,\phi)Y^{*}_{Lm_L^\prime}(\theta,\phi)
&=(-1)^{m_L^\prime}Y_{Lm_L}(\theta,\phi)Y_{L,-m_L^\prime}(\theta,\phi)\notag\\
&={}(-1)^{m_L^\prime}\sum_{\ell=0}^{2L}\sum_{\mu=-\ell}^{\ell}
\sqrt{\frac{(2L+1)^2}{4\pi(2\ell+1)}}
\cg{L}{0}{L}{0}{\ell}{0}
\cg{L}{m_L}{L}{(-m_L^\prime)}{\ell}{\mu}
Y_{\ell\mu}(\theta,\phi),
\label{Ylm_exansion}
\end{align}
Substituting Eq.~\eqref{Ylm_exansion} into Eq.~\eqref{eq:Wsimplified}, one can obtain
\begin{align}
\mathcal W(\theta,\phi)
&=\sum_{M,M^{\prime}}\rho_{MM^{\prime}}\sum_{m_L,m_S,m_L^{\prime}}
\langle L m_L,Sm_S|JM\rangle\langle JM^\prime|Lm_L^\prime,Sm_S\rangle Y_{Lm_L}(\theta,\phi)Y^{*}_{Lm_L^\prime}(\theta,\phi)\notag\\
&=\sum_{\ell=0}^{2L}\sum_{\mu=-\ell}^{\ell}Y_{\ell\mu}(\theta,\phi)
\sqrt{\frac{(2L+1)^2}{4\pi(2\ell+1)}}
\cg{L}{0}{L}{0}{\ell}{0}\notag\\
&\qquad \qquad \times \left[ \sum_{M,M^{\prime}}\rho_{MM^{\prime}}\sum_{m_L,m_S,m_L^{\prime}}(-1)^{m_L^{\prime}} \langle L m_L,Sm_S|JM\rangle\langle JM^\prime|Lm_L^\prime,Sm_S\rangle
\cg{L}{m_L}{L}{(-m_L^\prime)}{\ell}{\mu}\right].
\label{angular_distribution_simplify}
\end{align}
In this work, we adopt the
Condon--Shortley phase convention, under which
the Clebsch--Gordan coefficients are real. Therefore, $\langle JM^\prime|Lm_L^\prime,Sm_S\rangle=\langle Lm_L^\prime,Sm_S|JM^\prime\rangle$. Using the relation between the CG coefficient and the Wigner 3j symbol
\begin{equation}
\cg{j_1}{m_1}{j_2}{m_2}{j_3}{m_3}
=(-1)^{j_1-j_2+m_3}\sqrt{2j_3+1}
\thrj{j_1}{j_2}{j_3}{m_1}{m_2}{-m_3}
\label{eq:cg3j}
\end{equation}
and the permutation and reversal symmetry of Wigner 3j symbol, i.e.,
\begin{align}
    \thrj{j_1}{j_2}{j_3}{m_1}{m_2}{m_3}&=(-1)^{j_1+j_2+j_3}\thrj{j_1}{j_3}{j_2}{m_1}{m_3}{m_2}=(-1)^{j_1+j_2+j_3}\thrj{j_2}{j_1}{j_3}{m_2}{m_1}{m_3}\notag\\
    \thrj{j_1}{j_2}{j_3}{-m_1}{-m_2}{-m_3}&=(-1)^{j_1+j_2+j_3}\thrj{j_1}{j_2}{j_3}{m_1}{m_2}{m_3},
    \label{symmtry_3j}
\end{align}
one can obtain the following identities
\begin{align}
\label{LL}
\langle L0,L0|\ell0 \rangle&=\sqrt{2\ell+1}\thrj{L}{L}{\ell}{0}{0}{0},\\
    \cg{L}{m_L}{L}{(-m_L^\prime)}{\ell}{\mu}&=(-1)^{L+\mu-m_L}\sqrt{\tfrac{2\ell+1}{2L+1}}\langle Lm_L^\prime,\ell\mu|Lm_L\rangle.
\end{align}
Then using the Wigner $6j$ recoupling identity~\cite{Varshalovich:1988ifq}
\begin{equation}
\sum_{\alpha,\beta,\delta}
\langle a\alpha,b\beta|c\gamma\rangle
\langle d\delta,b\beta|e\epsilon\rangle
\langle a\alpha,f\varphi|d\delta\rangle=(-1)^{b+c+d+f}
\sqrt{(2c+1)(2d+1)}
\begin{Bmatrix}
a&b&c\\
e&f&d
\end{Bmatrix}
\langle c\gamma,f\varphi|e\epsilon\rangle,
\end{equation}
we can further simplify the following sum as
\begin{align}
    &\sum_{m_L,m_S,m_L^{\prime}}(-1)^{m_L^{\prime}} \langle L m_L,Sm_S|JM\rangle\langle JM^\prime|Lm_L^\prime,Sm_S\rangle
\cg{L}{m_L}{L}{(-m_L^\prime)}{\ell}{\mu}\notag\\
&=(-1)^L\sqrt{\frac{2\ell+1}{2L+1}}\sum_{m_L,m_S,m_L^{\prime}}\langle Lm_L^\prime,Sm_S|JM^\prime\rangle \langle L m_L,Sm_S|JM\rangle
\langle Lm_L^\prime,\ell\mu|Lm_L\rangle\notag\\
&=(-1)^{J+S+\ell}\sqrt{(2\ell+1)(2J+1)}\sixj{L}{S}{J}{J}{\ell}{L}\langle JM^\prime,\ell\mu|JM\rangle\notag\\
&=(-1)^{2J+S+M}(2J+1)\sqrt{(2\ell+1)}\sixj{L}{J}{S}{J}{L}{\ell} \thrj{J}{\ell}{J}{M^\prime}{\mu}{-M}.
\label{wigner_6j}
\end{align}
The Wigner-Eckart theorem gives
\begin{equation}
     \thrj{J}{\ell}{J}{-M^\prime}{-\mu}{M}=(-1)^{J-M^\prime}\frac{\langle JM^\prime|\hat{T}^{(\ell)}_{-\mu}|JM\rangle}{\langle J||\hat{T}^{(\ell)}||J\rangle},
     \label{W_E theorem}
\end{equation}
where $\hat{T}^{(\ell)}_{-\mu}$ denotes the $-\mu$th component of the irreducible spherical tensor of rank-$\ell$ and $\langle J||\hat{T}^{(\ell)}||J\rangle$ is the corresponding reduced matrix element. Meanwhile, the triangle condition  of the Wigner 3 j symbol in Eq.~\eqref{W_E theorem} requires that $\ell \leq 2J$. Otherwise  \(\bigl(\begin{smallmatrix}
J & \ell & J\\
-M^\prime & -\mu & M
\end{smallmatrix}\bigr)\) vanishes.
Substituting Eq.~\eqref{wigner_6j} and Eq.~\eqref{W_E theorem} into Eq.~\eqref{angular_distribution_simplify}, one can see
\begin{align}
\mathcal W(\theta,\phi)
&=\sum_{\ell=0}^{min(2L,2J)}\sum_{\mu=-\ell}^{\ell}Y_{\ell\mu}(\theta,\phi)
\frac{2L+1}{\sqrt{4\pi}}
 \thrj{L}{L}{\ell}{0}{0}{0}\notag\\
&\qquad \qquad \times \left[ \sum_{M,M^{\prime}}\rho_{MM^{\prime}}(-1)^{2J+S+M}(2J+1)\sqrt{(2\ell+1)}\sixj{L}{J}{S}{J}{L}{\ell} (-1)^{2J+\ell}(-1)^{J-M^\prime}\frac{\langle JM^\prime|\hat{T}^{(\ell)}_{-\mu}|JM\rangle}{\langle J||\hat{T}^{(\ell)}||J\rangle}\right]\notag\\
&=\sum_{\ell=0}^{min(2L,2J)}\sum_{\mu=-\ell}^{\ell}Y_{\ell\mu}(\theta,\phi)\sqrt{\frac{2\ell+1}{4\pi}}(-1)^{J+S+\ell+\mu}(2L+1)(2J+1)\thrj{L}{L}{\ell}{0}{0}{0}\sixj{L}{J}{S}{J}{L}{\ell} \sum_{M,M^{\prime}}\rho_{MM^{\prime}}\frac{\langle JM^\prime|\hat{T}^{(\ell)}_{-\mu}|JM\rangle}{\langle J||\hat{T}^{(\ell)}||J\rangle}\notag\\
&=\sum_{\ell=0}^{min(2L,2J)}\sum_{\mu=-\ell}^{\ell}Y_{\ell\mu}(\theta,\phi)\sqrt{\frac{2\ell+1}{4\pi}}(-1)^{J+S+\ell+\mu}(2L+1)(2J+1)\thrj{L}{L}{\ell}{0}{0}{0}\sixj{L}{J}{S}{J}{L}{\ell} \frac{\textbf{Tr}[\rho\hat{T}^{(\ell)}_{-\mu}]}{\langle J||\hat{T}^{(\ell)}||J\rangle}.
\end{align}
In order to make the expressions more compact, we introduce the following notation
\begin{equation}
\begin{aligned}
C_\ell(L,S,J)
={}&(-1)^{J+S+\ell}(2J+1)(2L+1)
\begin{pmatrix}
L&L&\ell\\
0&0&0
\end{pmatrix}
\begin{Bmatrix}
L&J&S\\
J&L&\ell
\end{Bmatrix}.
\end{aligned}
\label{c_l}
\end{equation}
Using the permutation symmetry of the Wigner 3j symbol in Eq.~\eqref{symmtry_3j}, one can see \(\bigl(\begin{smallmatrix}
L & L & \ell\\
0 & 0 & 0
\end{smallmatrix}\bigr)\) =$(-1)^{2L+\ell}$\(\bigl(\begin{smallmatrix}
L & L & \ell\\
0 & 0 & 0
\end{smallmatrix}\bigr)\) , which indicates that $C_{\ell}(L,S,J)=0$ if $\ell$ is odd. Finally, we obtain a general expression for the angular distribution of two-body decay in terms of the spherical harmonics
\begin{align}
    \mathcal W(\theta,\phi)&=\sum_{\substack{\ell=0\\\ell\ \mathrm{even}}}^{min(2L,2J)}\sqrt{\frac{2\ell+1}{4\pi}}C_{\ell}(L,S,J) \sum_{\mu=-\ell}^{\ell}(-1)^{\mu}\frac{\textbf{Tr}[\rho\hat{T}^{(\ell)}_{-\mu}]}{\langle J||\hat{T}^{(\ell)}||J\rangle}Y_{\ell\mu}(\theta,\phi)\notag\\
    &=\sum_{\substack{\ell=0\\ \ell\ \mathrm{even}}}^{\min(2L,2J)}
\sqrt{\frac{2\ell+1}{4\pi}} C_\ell(L,S,J)
\sum_{\mu=-\ell}^{\ell}
\frac{\operatorname{Tr}[\rho\hat{T}_\mu^{(\ell)}]}
{\langle J\Vert\hat{T}^{(\ell)}\Vert J\rangle}
Y_{\ell \mu}^{*}(\Omega).
\end{align}
If we further assume the density matrix is diagonal, i.e., $\rho_{MM^\prime}=\rho_{MM}\delta_{MM^\prime}$, then
\begin{equation}
    \textbf{Tr}[\rho\hat{T}^{(\ell)}_{-\mu}]=\sum_{M=-J}^{J}\rho_{MM}\langle JM|\hat{T}^{(\ell)}_{-\mu}|JM\rangle=0 \quad \text{for} \quad\mu \neq 0.
\end{equation}
The angular distribution formula can be further simplified as 
\begin{align}
    \mathcal W(\theta,\phi)&=\sum_{\substack{\ell=0\\\ell\ \mathrm{even}}}^{min(2L,2J)}\sqrt{\frac{2\ell+1}{4\pi}}C_{\ell}(L,S,J) \frac{\textbf{Tr}[\rho\hat{T}^{(\ell)}_{0}]}{\langle J||\hat{T}^{(\ell)}||J\rangle}Y_{\ell 0}(\theta,\phi)\notag\\
    &=\frac{1}{4\pi}\sum_{\substack{\ell=0\\\ell\ \mathrm{even}}}^{min(2L,2J)}(2\ell+1)C_{\ell}(L,S,J) \frac{\textbf{Tr}[\rho\hat{T}^{(\ell)}_{0}]}{\langle J||\hat{T}^{(\ell)}||J\rangle}P_{\ell}(\cos{\theta}),
    \label{general-form-angular-distribution}
\end{align}
where $P_{\ell}(\cos{\theta})$ is the Legendre polynomial and we use the relation $Y_{\ell 0 }(\theta,\phi)=\sqrt{\tfrac{2\ell+1}{4\pi}}P_{\ell}(\cos{\theta})$ . It is noted that the ratio $\textbf{Tr}[\rho \hat{T}^{(\ell)}_0]/\langle J||\hat{T}^{(\ell)}||J\rangle$ is  the Fano statistical tensor~\cite{Devanathan2002, PhysRev.108.362, FanoRacah1959}, which characterizes the anisotropy of the initial-state magnetic-substate population distribution. Usually, oriented 
systems that can be described by statistical tensors of odd rank are said to 
be polarized whereas those described by statistical tensors of even rank are 
said to be aligned. Here since only $\ell$-even terms contribute, we can only acquire spin alignment information from a two-body decay with a pure decay channel $J\rightarrow L\otimes S$. In particular, the angular distribution is exactly isotropic for $J=0$ or $1/2$, as well as for $L=0$, since only the $\ell=0$ term is allowed in these cases.

\section{The angular distribution of two-body decay within the thermal model}
\label{Appendix_B}
\renewcommand{\theequation}{B.\arabic{equation}}
\setcounter{equation}{0}
We now apply the general expression in Eq.~(\ref{general-form-angular-distribution}) to
the thermal spin-density matrix in Eq.~(\ref{density-matrix}). Choosing the quantization
axis along the angular velocity, the spin density matrix is
\begin{equation}
    \rho_{MM}
    =\frac{e^{2MP}}{Z(P)},
    \quad
    Z(P)=\sum_{M=-J}^{J}e^{2MP},
    \label{eq:thermal_density}
\end{equation}
where $P=\omega/(2T)$. Then the ensemble average of the zeroth component of the irreducible spherical tensor of rank-$\ell$ can be expressed as

\begin{align}
\textbf{Tr}\left(\hat{\rho}\hat{T}_0^{(\ell)}\right)
&= \frac{1}{Z(P)}
\sum_{M=-J}^{J} e^{2MP}
\langle JM|\hat{T}_0^{(\ell)}|JM\rangle = \frac{1}{Z(P)}
\sum_{n=0}^{\infty}\frac{(2P)^n}{n!}
\sum_{M=-J}^{J}M^n
\langle JM|\hat{T}_0^{(\ell)}|JM\rangle \notag\\
&= \frac{1}{Z(P)}
\sum_{n=0}^{\infty}\frac{(2P)^n}{n!}
\sum_{M=-J}^{J}
\langle JM|(\hat{J}_z)^n|JM\rangle
\langle JM|\hat{T}_0^{(\ell)}|JM\rangle = \frac{1}{Z(P)}
\sum_{n=0}^{\infty}\frac{(2P)^n}{n!}
\textbf{Tr}\left[
(\hat{J}_z)^n\hat{T}_0^{(\ell)}
\right].
\end{align}
For a fixed angular momentum $J$, let $\mathcal{H}_J$ denote
the  spin-J Hilbert space, which represents
the $(2J+1)$-dimensional irreducible representation of the group SU(2). And we denote by $\text{Hom}(\mathcal{H}_J,\mathcal{H}_J)$ the vector space of all linear
operators acting on $\mathcal{H}_J$, i.e., linear maps from
$\mathcal{H}_J$ to itself. Since $\mathcal{H}_J$ is finite-dimensional, there exists a canonical isomorphism $\operatorname{Hom}(\mathcal{H}_J,\mathcal{H}_J) \cong \mathcal{H}_J \otimes \mathcal{H}_J^{*}$, where $\mathcal{H}_J^{*}$ denotes the dual space of $\mathcal{H}_J$. Thus, under rotations, the linear operators in $\text{Hom}(\mathcal{H}_J,\mathcal{H}_J)$
transform according to this tensor-product representation
$\mathcal{H}_J\otimes\mathcal{H}_J^*$.
Since the irreducible representations of SU(2) are self-dual, i.e., $\mathcal{H}_J\simeq \mathcal{H}_J^*$,
the operator space admits the following irreducible decomposition:
\begin{equation}
    \text{Hom}(\mathcal{H}_J,\mathcal{H}_J)
    \cong
    \mathcal{H}_J\otimes\mathcal{H}_J \cong \bigoplus_{k=0}^{2J}\mathcal{H}_k.
\end{equation}
Consequently, the irreducible spherical tensor operators
$\{\hat{T}_q^{(k)}\}$, with $k=0,\ldots,2J$ and
$q=-k,\ldots,k$, form a complete orthogonal basis in the
operator space $\text{Hom}(\mathcal{H}_J,\mathcal{H}_J)$.
Therefore, $\hat{J}_z^n$ can be expanded as
\begin{equation}
\hat{J}_z^n
=
\sum_{k=0}^{2J}\sum_{q=-k}^{k}
C_{kq}\hat{T}^{(k)}_q,\quad C_{kq}
=\frac{1}{N_k}
\operatorname{Tr}\left[
\hat{T}^{(k)\dagger}_q\hat{J}_z^n
\right],
\end{equation}
where we have used the orthogonality relations of the irreducible spherical tensor operators $\textbf{Tr}[\hat{T}^{(k)\dagger}_q \hat{T}^{(k^{\prime})}_{q^{\prime}}]=N_k\delta_{kk^{\prime}} \delta_{qq^{\prime}}$, with $N_k$ being a normalization factor determined by the chosen convention for the tensor operators. 
Since
$\langle JM'|\hat{J}_z^n|JM\rangle
=M^n\delta_{MM'}$,
the coefficients $C_{kq}$ vanish for $q\neq 0$.
Furthermore, $\hat{J}_z^n$ is a product of $n$
rank-one tensor operators. According to the
angular-momentum addition rules, its irreducible
decomposition cannot contain tensor operators
of rank higher than $n$.
Therefore, $C_{k0}=0$ for $k>n$. Then we obtain
\begin{equation}
\hat{J}_z^n
=
\sum_{k=0}^{\min(n,2J)}
C_{k0}\hat{T}^{(k)}_0
,
\end{equation}
which implies that  $\textbf{Tr}\left[
(\hat{J}_z)^n\hat{T}_0^{(\ell)}
\right]=0$ for $n<\ell$. Then one can see
\begin{equation}
    \textbf{Tr}\left(\hat{\rho}\hat{T}_0^{(\ell)}\right)=\frac{1}{Z(P)}
\sum_{n=\ell}^{\infty}\frac{(2P)^n}{n!}
\textbf{Tr}\left[
(\hat{J}_z)^n\hat{T}_0^{(\ell)}
\right]=O(P^{\ell}).
\label{fano-approx}
\end{equation}
In the present work, we consider the small-polarization
regime, $P=\omega/(2T)\ll 1$. If we only retain terms up to
$\mathcal{O}(P^2)$, then we just need to further calculate the two contributions of $
\ell=0,2$ due to Eq.~(\ref{fano-approx}). For the irreducible spherical tensor operators, they can be constructed
using the angular momentum operators in general.
In particular, the zeroth components of the rank-zero and rank-two irreducible spherical tensors are
\begin{equation}
\begin{aligned}
\hat{T}_0^{(0)}
&=\hat{I},\\
\hat{T}_0^{(2)}
&=\left[\hat{\boldsymbol J}
\otimes\hat{\boldsymbol J}\right]^{(2)}_0=\frac{1}{\sqrt{6}}
\left(3\hat{J}_z^2-\hat{\boldsymbol J}^{\,2}\right).
\end{aligned}
\end{equation}
For the ensemble average term $\textbf{Tr}[
\hat{\rho}\hat{T}_0^{(0)}]$, using
$\textbf{Tr}\hat{\rho}=1$, we obtain
$\textbf{Tr}[
\hat{\rho}\hat{T}_0^{(0)}]=1$.
For the ensemble average term $\textbf{Tr}[
\hat{\rho}\hat{T}_0^{(2)}]$, we have $\textbf{Tr}[
\hat{\rho}\hat{T}_0^{(2)}]=\tfrac{1}{\sqrt{6}}[3\langle\hat{J}_z^2\rangle-J(J+1)]$. Expanding the thermal average in the
small-polarization limit gives
\begin{equation}
\textbf{Tr}[
\hat{\rho}\hat{T}_0^{(2)}]
=
\frac{2J(J+1)[4J(J+1)-3]}{15\sqrt{6}}P^2
+\mathcal{O}(P^4).
\end{equation}
{The Wigner \(3j\) and \(6j\) symbols vanish unless the standard selection rules are satisfied. When these conditions are met, they can be evaluated using the following Racah formulas}~\cite{Varshalovich:1988ifq}:
\begin{equation}
\begin{aligned}
\begin{pmatrix}
j_1 & j_2 & j_3\\
m_1 & m_2 & m_3
\end{pmatrix}
={}&
(-1)^{j_1-j_2-m_3}
\Delta(j_1,j_2,j_3)
\sqrt{
\prod_{i=1}^{3}
(j_i+m_i)!(j_i-m_i)!
}
\\
&\times
\sum_z
\Bigg[
\frac{(-1)^z}{
z!(j_1+j_2-j_3-z)!
}
\frac{1}{
(j_1-m_1-z)!(j_2+m_2-z)!
}
\frac{1}{
(j_3-j_2+m_1+z)!
(j_3-j_1-m_2+z)!
}
\Bigg]
\end{aligned}
\end{equation}
and
\begin{equation}
\begin{aligned}
\begin{Bmatrix}
a & b & c\\
d & e & f
\end{Bmatrix}
={}&
\Delta(a,b,c)\Delta(a,e,f)
\Delta(d,b,f)\Delta(d,e,c)
\sum_z
\Bigg[
\frac{(-1)^z(z+1)!}{
(z-a-b-c)!(z-a-e-f)!
}
\\
&\qquad\times
\frac{1}{
(z-d-b-f)!(z-d-e-c)!
}
\frac{1}{(a+b+d+e-z)!}
\frac{1}{
(a+c+d+f-z)!(b+c+e+f-z)!
}
\Bigg],
\end{aligned}
\end{equation}
where in both expressions, the summation runs over all integers
$z$ for which the arguments of all factorials are nonnegative and  the triangle coefficient is defined as
\begin{equation}
\Delta(x_1,x_2,x_3)=
\sqrt{
\frac{
(x_1+x_2-x_3)!
(x_1-x_2+x_3)!
(-x_1+x_2+x_3)!
}{
(x_1+x_2+x_3+1)!
}
}.
\end{equation}
Using the above Racah formulas, we can obtain:
\begin{equation}
\begin{aligned}
&\langle J\|\hat{T}^{(0)}\|J\rangle
=\sqrt{2J+1},\quad 
\langle J\|\hat{T}^{(2)}\|J\rangle
=\sqrt{
\frac{(2J+1)J(J+1)(4J(J+1)-3)}{6}
},\\
&C_0(L,S,J)=\sqrt{2J+1}, \quad C_2(L,S,J)
=
\frac{4J(J+1)L(L+1)-3K(K-1)}
{2(4L(L+1)-3)}
\sqrt{
\frac{2J+1}{J(J+1)(4J(J+1)-3)}
},
\end{aligned}
\end{equation}
where $
K=J(J+1)+L(L+1)-S(S+1)$ and $J\geq 1$ and  {$L \geq 1$} is assumed for the rank-two
contribution. Substituting these coefficients
and the statistical-tensor factors into
Eq.~(\ref{general-form-angular-distribution}) and integrating over the azimuthal angle, we obtain the polar-angle distribution in the thermal model
\begin{equation}
W(\theta)=\frac12\left[1+C_{JLS}P^2(1+3\cos2\theta)\right]+O(P^4),
\end{equation}
with the channel-dependent coefficient
\begin{equation}
C_{JLS}=\frac{4J(J+1)L(L+1)-3K(K-1)}{12(4L(L+1)-3)}.
\end{equation}
{For $L=0$,the coupling condition requires $J=S$, giving $C_{JLS}=0$.} For $J=0$, the coupling condition requires $L=S$,
giving $C_{JLS}=0$.
For $J=1/2$, the allowed couplings are
$S=L\pm1/2$, which lead to $K=-L$ or $K=L+1$,
respectively. In either case,
$K(K-1)=L(L+1)$,
again yielding $C_{JLS}=0$. So the above formula is generally satisfied for all $J$ up to order $P^2$.

\end{widetext}

\begin{thebibliography}{70}%
\makeatletter
\providecommand \@ifxundefined [1]{%
 \@ifx{#1\undefined}
}%
\providecommand \@ifnum [1]{%
 \ifnum #1\expandafter \@firstoftwo
 \else \expandafter \@secondoftwo
 \fi
}%
\providecommand \@ifx [1]{%
 \ifx #1\expandafter \@firstoftwo
 \else \expandafter \@secondoftwo
 \fi
}%
\providecommand \natexlab [1]{#1}%
\providecommand \enquote  [1]{``#1''}%
\providecommand \bibnamefont  [1]{#1}%
\providecommand \bibfnamefont [1]{#1}%
\providecommand \citenamefont [1]{#1}%
\providecommand \href@noop [0]{\@secondoftwo}%
\providecommand \href [0]{\begingroup \@sanitize@url \@href}%
\providecommand \@href[1]{\@@startlink{#1}\@@href}%
\providecommand \@@href[1]{\endgroup#1\@@endlink}%
\providecommand \@sanitize@url [0]{\catcode `\\12\catcode `\$12\catcode
  `\&12\catcode `\#12\catcode `\^12\catcode `\_12\catcode `\%12\relax}%
\providecommand \@@startlink[1]{}%
\providecommand \@@endlink[0]{}%
\providecommand \url  [0]{\begingroup\@sanitize@url \@url }%
\providecommand \@url [1]{\endgroup\@href {#1}{\urlprefix }}%
\providecommand \urlprefix  [0]{URL }%
\providecommand \Eprint [0]{\href }%
\providecommand \doibase [0]{https://doi.org/}%
\providecommand \selectlanguage [0]{\@gobble}%
\providecommand \bibinfo  [0]{\@secondoftwo}%
\providecommand \bibfield  [0]{\@secondoftwo}%
\providecommand \translation [1]{[#1]}%
\providecommand \BibitemOpen [0]{}%
\providecommand \bibitemStop [0]{}%
\providecommand \bibitemNoStop [0]{.\EOS\space}%
\providecommand \EOS [0]{\spacefactor3000\relax}%
\providecommand \BibitemShut  [1]{\csname bibitem#1\endcsname}%
\let\auto@bib@innerbib\@empty
\bibitem [{\citenamefont {Liang}\ and\ \citenamefont
  {Wang}(2005{\natexlab{a}})}]{Liang:2004ph}%
  \BibitemOpen
  \bibfield  {author} {\bibinfo {author} {\bibfnamefont {Z.-T.}\ \bibnamefont
  {Liang}}\ and\ \bibinfo {author} {\bibfnamefont {X.-N.}\ \bibnamefont
  {Wang}},\ }\bibfield  {title} {\bibinfo {title} {{Globally polarized
  quark-gluon plasma in non-central A+A collisions}},\ }\href
  {https://doi.org/10.1103/PhysRevLett.94.102301} {\bibfield  {journal}
  {\bibinfo  {journal} {Phys. Rev. Lett.}\ }\textbf {\bibinfo {volume} {94}},\
  \bibinfo {pages} {102301} (\bibinfo {year} {2005}{\natexlab{a}})},\ \bibinfo
  {note} {[Erratum: Phys.Rev.Lett. 96, 039901 (2006)]}\BibitemShut {NoStop}%
\bibitem [{\citenamefont {Liang}\ and\ \citenamefont
  {Wang}(2005{\natexlab{b}})}]{Liang:2004xn}%
  \BibitemOpen
  \bibfield  {author} {\bibinfo {author} {\bibfnamefont {Z.-T.}\ \bibnamefont
  {Liang}}\ and\ \bibinfo {author} {\bibfnamefont {X.-N.}\ \bibnamefont
  {Wang}},\ }\bibfield  {title} {\bibinfo {title} {{Spin alignment of vector
  mesons in non-central A+A collisions}},\ }\href
  {https://doi.org/10.1016/j.physletb.2005.09.060} {\bibfield  {journal}
  {\bibinfo  {journal} {Phys. Lett. B}\ }\textbf {\bibinfo {volume} {629}},\
  \bibinfo {pages} {20} (\bibinfo {year} {2005}{\natexlab{b}})}\BibitemShut
  {NoStop}%
\bibitem [{\citenamefont {Voloshin}(2004)}]{Voloshin:2004ha}%
  \BibitemOpen
  \bibfield  {author} {\bibinfo {author} {\bibfnamefont {S.~A.}\ \bibnamefont
  {Voloshin}},\ }\href@noop {} {\bibinfo {title} {{Polarized secondary
  particles in unpolarized high energy hadron-hadron collisions?}}} (\bibinfo
  {year} {2004}),\ \Eprint {https://arxiv.org/abs/nucl-th/0410089}
  {arXiv:nucl-th/0410089} \BibitemShut {NoStop}%
\bibitem [{\citenamefont {Betz}\ \emph {et~al.}(2007)\citenamefont {Betz},
  \citenamefont {Gyulassy},\ and\ \citenamefont {Torrieri}}]{Betz:2007kg}%
  \BibitemOpen
  \bibfield  {author} {\bibinfo {author} {\bibfnamefont {B.}~\bibnamefont
  {Betz}}, \bibinfo {author} {\bibfnamefont {M.}~\bibnamefont {Gyulassy}},\
  and\ \bibinfo {author} {\bibfnamefont {G.}~\bibnamefont {Torrieri}},\
  }\bibfield  {title} {\bibinfo {title} {{Polarization probes of vorticity in
  heavy ion collisions}},\ }\href {https://doi.org/10.1103/PhysRevC.76.044901}
  {\bibfield  {journal} {\bibinfo  {journal} {Phys. Rev. C}\ }\textbf {\bibinfo
  {volume} {76}},\ \bibinfo {pages} {044901} (\bibinfo {year}
  {2007})}\BibitemShut {NoStop}%
\bibitem [{\citenamefont {Becattini}\ \emph {et~al.}(2008)\citenamefont
  {Becattini}, \citenamefont {Piccinini},\ and\ \citenamefont
  {Rizzo}}]{Becattini:2007sr}%
  \BibitemOpen
  \bibfield  {author} {\bibinfo {author} {\bibfnamefont {F.}~\bibnamefont
  {Becattini}}, \bibinfo {author} {\bibfnamefont {F.}~\bibnamefont
  {Piccinini}},\ and\ \bibinfo {author} {\bibfnamefont {J.}~\bibnamefont
  {Rizzo}},\ }\bibfield  {title} {\bibinfo {title} {{Angular momentum
  conservation in heavy ion collisions at very high energy}},\ }\href
  {https://doi.org/10.1103/PhysRevC.77.024906} {\bibfield  {journal} {\bibinfo
  {journal} {Phys. Rev. C}\ }\textbf {\bibinfo {volume} {77}},\ \bibinfo
  {pages} {024906} (\bibinfo {year} {2008})}\BibitemShut {NoStop}%
\bibitem [{\citenamefont {Gao}\ \emph {et~al.}(2008)\citenamefont {Gao},
  \citenamefont {Chen}, \citenamefont {Deng}, \citenamefont {Liang},
  \citenamefont {Wang},\ and\ \citenamefont {Wang}}]{Gao:2007bc}%
  \BibitemOpen
  \bibfield  {author} {\bibinfo {author} {\bibfnamefont {J.-H.}\ \bibnamefont
  {Gao}}, \bibinfo {author} {\bibfnamefont {S.-W.}\ \bibnamefont {Chen}},
  \bibinfo {author} {\bibfnamefont {W.-t.}\ \bibnamefont {Deng}}, \bibinfo
  {author} {\bibfnamefont {Z.-T.}\ \bibnamefont {Liang}}, \bibinfo {author}
  {\bibfnamefont {Q.}~\bibnamefont {Wang}},\ and\ \bibinfo {author}
  {\bibfnamefont {X.-N.}\ \bibnamefont {Wang}},\ }\bibfield  {title} {\bibinfo
  {title} {{Global quark polarization in non-central A+A collisions}},\ }\href
  {https://doi.org/10.1103/PhysRevC.77.044902} {\bibfield  {journal} {\bibinfo
  {journal} {Phys. Rev. C}\ }\textbf {\bibinfo {volume} {77}},\ \bibinfo
  {pages} {044902} (\bibinfo {year} {2008})}\BibitemShut {NoStop}%
\bibitem [{\citenamefont {Adamczyk}\ \emph {et~al.}(2017)\citenamefont
  {Adamczyk} \emph {et~al.}}]{STAR:2017ckg}%
  \BibitemOpen
  \bibfield  {author} {\bibinfo {author} {\bibfnamefont {L.}~\bibnamefont
  {Adamczyk}} \emph {et~al.} (\bibinfo {collaboration} {STAR}),\ }\bibfield
  {title} {\bibinfo {title} {{Global $\Lambda$ hyperon polarization in nuclear
  collisions: evidence for the most vortical fluid}},\ }\href
  {https://doi.org/10.1038/nature23004} {\bibfield  {journal} {\bibinfo
  {journal} {Nature}\ }\textbf {\bibinfo {volume} {548}},\ \bibinfo {pages}
  {62} (\bibinfo {year} {2017})}\BibitemShut {NoStop}%
\bibitem [{\citenamefont {Adam}\ \emph {et~al.}(2018)\citenamefont {Adam} \emph
  {et~al.}}]{STAR:2018gyt}%
  \BibitemOpen
  \bibfield  {author} {\bibinfo {author} {\bibfnamefont {J.}~\bibnamefont
  {Adam}} \emph {et~al.} (\bibinfo {collaboration} {STAR}),\ }\bibfield
  {title} {\bibinfo {title} {{Global polarization of $\Lambda$ hyperons in
  Au+Au collisions at $\sqrt{s_{_{NN}}}$ = 200 GeV}},\ }\href
  {https://doi.org/10.1103/PhysRevC.98.014910} {\bibfield  {journal} {\bibinfo
  {journal} {Phys. Rev. C}\ }\textbf {\bibinfo {volume} {98}},\ \bibinfo
  {pages} {014910} (\bibinfo {year} {2018})}\BibitemShut {NoStop}%
\bibitem [{\citenamefont {Acharya}\ \emph {et~al.}(2020)\citenamefont {Acharya}
  \emph {et~al.}}]{ALICE:2019onw}%
  \BibitemOpen
  \bibfield  {author} {\bibinfo {author} {\bibfnamefont {S.}~\bibnamefont
  {Acharya}} \emph {et~al.} (\bibinfo {collaboration} {ALICE}),\ }\bibfield
  {title} {\bibinfo {title} {{Global polarization of $\Lambda \bar \Lambda$
  hyperons in Pb-Pb collisions at $\sqrt {s_{NN}}$ = 2.76 and 5.02 TeV}},\
  }\href {https://doi.org/10.1103/PhysRevC.101.044611} {\bibfield  {journal}
  {\bibinfo  {journal} {Phys. Rev. C}\ }\textbf {\bibinfo {volume} {101}},\
  \bibinfo {pages} {044611} (\bibinfo {year} {2020})},\ \bibinfo {note}
  {[Erratum: Phys.Rev.C 105, 029902 (2022)]}\BibitemShut {NoStop}%
\bibitem [{\citenamefont {Karpenko}\ and\ \citenamefont
  {Becattini}(2017)}]{Karpenko:2016jyx}%
  \BibitemOpen
  \bibfield  {author} {\bibinfo {author} {\bibfnamefont {I.}~\bibnamefont
  {Karpenko}}\ and\ \bibinfo {author} {\bibfnamefont {F.}~\bibnamefont
  {Becattini}},\ }\bibfield  {title} {\bibinfo {title} {{Study of $\Lambda $
  polarization in relativistic nuclear collisions at $\sqrt{s_\mathrm
  {NN}}=7.7$ \textendash{}200 GeV}},\ }\href
  {https://doi.org/10.1140/epjc/s10052-017-4765-1} {\bibfield  {journal}
  {\bibinfo  {journal} {Eur. Phys. J. C}\ }\textbf {\bibinfo {volume} {77}},\
  \bibinfo {pages} {213} (\bibinfo {year} {2017})}\BibitemShut {NoStop}%
\bibitem [{\citenamefont {Li}\ \emph {et~al.}(2017)\citenamefont {Li},
  \citenamefont {Pang}, \citenamefont {Wang},\ and\ \citenamefont
  {Xia}}]{Li:2017slc}%
  \BibitemOpen
  \bibfield  {author} {\bibinfo {author} {\bibfnamefont {H.}~\bibnamefont
  {Li}}, \bibinfo {author} {\bibfnamefont {L.-G.}\ \bibnamefont {Pang}},
  \bibinfo {author} {\bibfnamefont {Q.}~\bibnamefont {Wang}},\ and\ \bibinfo
  {author} {\bibfnamefont {X.-L.}\ \bibnamefont {Xia}},\ }\bibfield  {title}
  {\bibinfo {title} {{Global $\Lambda$ polarization in heavy-ion collisions
  from a transport model}},\ }\href
  {https://doi.org/10.1103/PhysRevC.96.054908} {\bibfield  {journal} {\bibinfo
  {journal} {Phys. Rev. C}\ }\textbf {\bibinfo {volume} {96}},\ \bibinfo
  {pages} {054908} (\bibinfo {year} {2017})}\BibitemShut {NoStop}%
\bibitem [{\citenamefont {Sun}\ and\ \citenamefont {Ko}(2017)}]{Sun:2017xhx}%
  \BibitemOpen
  \bibfield  {author} {\bibinfo {author} {\bibfnamefont {Y.}~\bibnamefont
  {Sun}}\ and\ \bibinfo {author} {\bibfnamefont {C.~M.}\ \bibnamefont {Ko}},\
  }\bibfield  {title} {\bibinfo {title} {{$\Lambda$ hyperon polarization in
  relativistic heavy ion collisions from a chiral kinetic approach}},\ }\href
  {https://doi.org/10.1103/PhysRevC.96.024906} {\bibfield  {journal} {\bibinfo
  {journal} {Phys. Rev. C}\ }\textbf {\bibinfo {volume} {96}},\ \bibinfo
  {pages} {024906} (\bibinfo {year} {2017})}\BibitemShut {NoStop}%
\bibitem [{\citenamefont {Wei}\ \emph {et~al.}(2019)\citenamefont {Wei},
  \citenamefont {Deng},\ and\ \citenamefont {Huang}}]{Wei:2018zfb}%
  \BibitemOpen
  \bibfield  {author} {\bibinfo {author} {\bibfnamefont {D.-X.}\ \bibnamefont
  {Wei}}, \bibinfo {author} {\bibfnamefont {W.-T.}\ \bibnamefont {Deng}},\ and\
  \bibinfo {author} {\bibfnamefont {X.-G.}\ \bibnamefont {Huang}},\ }\bibfield
  {title} {\bibinfo {title} {{Thermal vorticity and spin polarization in
  heavy-ion collisions}},\ }\href {https://doi.org/10.1103/PhysRevC.99.014905}
  {\bibfield  {journal} {\bibinfo  {journal} {Phys. Rev. C}\ }\textbf {\bibinfo
  {volume} {99}},\ \bibinfo {pages} {014905} (\bibinfo {year}
  {2019})}\BibitemShut {NoStop}%
\bibitem [{\citenamefont {Deng}\ \emph {et~al.}(2022)\citenamefont {Deng},
  \citenamefont {Huang},\ and\ \citenamefont {Ma}}]{Deng:2021miw}%
  \BibitemOpen
  \bibfield  {author} {\bibinfo {author} {\bibfnamefont {X.-G.}\ \bibnamefont
  {Deng}}, \bibinfo {author} {\bibfnamefont {X.-G.}\ \bibnamefont {Huang}},\
  and\ \bibinfo {author} {\bibfnamefont {Y.-G.}\ \bibnamefont {Ma}},\
  }\bibfield  {title} {\bibinfo {title} {{Lambda polarization in 108Ag+108Ag
  and 197Au+197Au collisions around a few GeV}},\ }\href
  {https://doi.org/10.1016/j.physletb.2022.137560} {\bibfield  {journal}
  {\bibinfo  {journal} {Phys. Lett. B}\ }\textbf {\bibinfo {volume} {835}},\
  \bibinfo {pages} {137560} (\bibinfo {year} {2022})}\BibitemShut {NoStop}%
\bibitem [{\citenamefont {Yi}\ \emph {et~al.}(2026)\citenamefont {Yi},
  \citenamefont {Pu}, \citenamefont {Pang}, \citenamefont {Qin},\ and\
  \citenamefont {Wang}}]{Yi:2026rbz}%
  \BibitemOpen
  \bibfield  {author} {\bibinfo {author} {\bibfnamefont {C.}~\bibnamefont
  {Yi}}, \bibinfo {author} {\bibfnamefont {S.}~\bibnamefont {Pu}}, \bibinfo
  {author} {\bibfnamefont {L.-G.}\ \bibnamefont {Pang}}, \bibinfo {author}
  {\bibfnamefont {G.-Y.}\ \bibnamefont {Qin}},\ and\ \bibinfo {author}
  {\bibfnamefont {X.-N.}\ \bibnamefont {Wang}},\ }\bibfield  {title} {\bibinfo
  {title} {{Global polarization of $\Lambda$ hyperons and its sensitivity to
  equations of state in low-energy heavy-ion collisions}},\ }\href@noop {} {\
  (\bibinfo {year} {2026})},\ \Eprint {https://arxiv.org/abs/2603.27521}
  {arXiv:2603.27521 [nucl-th]} \BibitemShut {NoStop}%
\bibitem [{\citenamefont {Li}\ \emph {et~al.}(2026)\citenamefont {Li},
  \citenamefont {Yi}, \citenamefont {Wu}, \citenamefont {Pu},\ and\
  \citenamefont {Qin}}]{Li:2026udm}%
  \BibitemOpen
  \bibfield  {author} {\bibinfo {author} {\bibfnamefont {G.-H.}\ \bibnamefont
  {Li}}, \bibinfo {author} {\bibfnamefont {C.}~\bibnamefont {Yi}}, \bibinfo
  {author} {\bibfnamefont {X.-Y.}\ \bibnamefont {Wu}}, \bibinfo {author}
  {\bibfnamefont {S.}~\bibnamefont {Pu}},\ and\ \bibinfo {author}
  {\bibfnamefont {G.-Y.}\ \bibnamefont {Qin}},\ }\bibfield  {title} {\bibinfo
  {title} {{Global polarization of $\Lambda$, $\Xi^{-}$, and $\Omega^{-}$
  hyperons in Au+Au collisions at RHIC BES-II energies}},\ }\href@noop {} {\
  (\bibinfo {year} {2026})},\ \Eprint {https://arxiv.org/abs/2606.10341}
  {arXiv:2606.10341 [nucl-th]} \BibitemShut {NoStop}%
\bibitem [{\citenamefont {Adam}\ \emph {et~al.}(2019)\citenamefont {Adam} \emph
  {et~al.}}]{STAR:2019erd}%
  \BibitemOpen
  \bibfield  {author} {\bibinfo {author} {\bibfnamefont {J.}~\bibnamefont
  {Adam}} \emph {et~al.} (\bibinfo {collaboration} {STAR}),\ }\bibfield
  {title} {\bibinfo {title} {{Polarization of $\Lambda$ ($\bar{\Lambda}$)
  hyperons along the beam direction in Au+Au collisions at $\sqrt{s_{_{NN}}}$ =
  200 GeV}},\ }\href {https://doi.org/10.1103/PhysRevLett.123.132301}
  {\bibfield  {journal} {\bibinfo  {journal} {Phys. Rev. Lett.}\ }\textbf
  {\bibinfo {volume} {123}},\ \bibinfo {pages} {132301} (\bibinfo {year}
  {2019})}\BibitemShut {NoStop}%
\bibitem [{\citenamefont {Acharya}\ \emph {et~al.}(2022)\citenamefont {Acharya}
  \emph {et~al.}}]{ALICE:2021pzu}%
  \BibitemOpen
  \bibfield  {author} {\bibinfo {author} {\bibfnamefont {S.}~\bibnamefont
  {Acharya}} \emph {et~al.} (\bibinfo {collaboration} {ALICE}),\ }\bibfield
  {title} {\bibinfo {title} {{Polarization of $\Lambda$ and $\bar \Lambda$
  Hyperons along the Beam Direction in Pb-Pb Collisions at $\sqrt
  {s_{NN}}$=5.02\,\,TeV}},\ }\href
  {https://doi.org/10.1103/PhysRevLett.128.172005} {\bibfield  {journal}
  {\bibinfo  {journal} {Phys. Rev. Lett.}\ }\textbf {\bibinfo {volume} {128}},\
  \bibinfo {pages} {172005} (\bibinfo {year} {2022})}\BibitemShut {NoStop}%
\bibitem [{\citenamefont {Xia}\ \emph {et~al.}(2018)\citenamefont {Xia},
  \citenamefont {Li}, \citenamefont {Tang},\ and\ \citenamefont
  {Wang}}]{Xia:2018tes}%
  \BibitemOpen
  \bibfield  {author} {\bibinfo {author} {\bibfnamefont {X.-L.}\ \bibnamefont
  {Xia}}, \bibinfo {author} {\bibfnamefont {H.}~\bibnamefont {Li}}, \bibinfo
  {author} {\bibfnamefont {Z.-B.}\ \bibnamefont {Tang}},\ and\ \bibinfo
  {author} {\bibfnamefont {Q.}~\bibnamefont {Wang}},\ }\bibfield  {title}
  {\bibinfo {title} {{Probing vorticity structure in heavy-ion collisions by
  local $\Lambda$ polarization}},\ }\href
  {https://doi.org/10.1103/PhysRevC.98.024905} {\bibfield  {journal} {\bibinfo
  {journal} {Phys. Rev. C}\ }\textbf {\bibinfo {volume} {98}},\ \bibinfo
  {pages} {024905} (\bibinfo {year} {2018})},\ \Eprint
  {https://arxiv.org/abs/1803.00867} {arXiv:1803.00867 [nucl-th]} \BibitemShut
  {NoStop}%
\bibitem [{\citenamefont {Fu}\ \emph {et~al.}(2021)\citenamefont {Fu},
  \citenamefont {Xu}, \citenamefont {Huang},\ and\ \citenamefont
  {Song}}]{Fu:2020oxj}%
  \BibitemOpen
  \bibfield  {author} {\bibinfo {author} {\bibfnamefont {B.}~\bibnamefont
  {Fu}}, \bibinfo {author} {\bibfnamefont {K.}~\bibnamefont {Xu}}, \bibinfo
  {author} {\bibfnamefont {X.-G.}\ \bibnamefont {Huang}},\ and\ \bibinfo
  {author} {\bibfnamefont {H.}~\bibnamefont {Song}},\ }\bibfield  {title}
  {\bibinfo {title} {{Hydrodynamic study of hyperon spin polarization in
  relativistic heavy ion collisions}},\ }\href
  {https://doi.org/10.1103/PhysRevC.103.024903} {\bibfield  {journal} {\bibinfo
   {journal} {Phys. Rev. C}\ }\textbf {\bibinfo {volume} {103}},\ \bibinfo
  {pages} {024903} (\bibinfo {year} {2021})}\BibitemShut {NoStop}%
\bibitem [{\citenamefont {Becattini}\ and\ \citenamefont
  {Karpenko}(2018)}]{Becattini:2017gcx}%
  \BibitemOpen
  \bibfield  {author} {\bibinfo {author} {\bibfnamefont {F.}~\bibnamefont
  {Becattini}}\ and\ \bibinfo {author} {\bibfnamefont {I.}~\bibnamefont
  {Karpenko}},\ }\bibfield  {title} {\bibinfo {title} {{Collective Longitudinal
  Polarization in Relativistic Heavy-Ion Collisions at Very High Energy}},\
  }\href {https://doi.org/10.1103/PhysRevLett.120.012302} {\bibfield  {journal}
  {\bibinfo  {journal} {Phys. Rev. Lett.}\ }\textbf {\bibinfo {volume} {120}},\
  \bibinfo {pages} {012302} (\bibinfo {year} {2018})}\BibitemShut {NoStop}%
\bibitem [{\citenamefont {Liu}\ \emph {et~al.}(2020)\citenamefont {Liu},
  \citenamefont {Sun},\ and\ \citenamefont {Ko}}]{Liu:2019krs}%
  \BibitemOpen
  \bibfield  {author} {\bibinfo {author} {\bibfnamefont {S.~Y.~F.}\
  \bibnamefont {Liu}}, \bibinfo {author} {\bibfnamefont {Y.}~\bibnamefont
  {Sun}},\ and\ \bibinfo {author} {\bibfnamefont {C.~M.}\ \bibnamefont {Ko}},\
  }\bibfield  {title} {\bibinfo {title} {{Spin Polarizations in a Covariant
  Angular-Momentum-Conserved Chiral Transport Model}},\ }\href
  {https://doi.org/10.1103/PhysRevLett.125.062301} {\bibfield  {journal}
  {\bibinfo  {journal} {Phys. Rev. Lett.}\ }\textbf {\bibinfo {volume} {125}},\
  \bibinfo {pages} {062301} (\bibinfo {year} {2020})}\BibitemShut {NoStop}%
\bibitem [{\citenamefont {Wu}\ \emph {et~al.}(2019)\citenamefont {Wu},
  \citenamefont {Pang}, \citenamefont {Huang},\ and\ \citenamefont
  {Wang}}]{Wu:2019eyi}%
  \BibitemOpen
  \bibfield  {author} {\bibinfo {author} {\bibfnamefont {H.-Z.}\ \bibnamefont
  {Wu}}, \bibinfo {author} {\bibfnamefont {L.-G.}\ \bibnamefont {Pang}},
  \bibinfo {author} {\bibfnamefont {X.-G.}\ \bibnamefont {Huang}},\ and\
  \bibinfo {author} {\bibfnamefont {Q.}~\bibnamefont {Wang}},\ }\bibfield
  {title} {\bibinfo {title} {{Local spin polarization in high energy heavy ion
  collisions}},\ }\href {https://doi.org/10.1103/PhysRevResearch.1.033058}
  {\bibfield  {journal} {\bibinfo  {journal} {Phys. Rev. Research.}\ }\textbf
  {\bibinfo {volume} {1}},\ \bibinfo {pages} {033058} (\bibinfo {year}
  {2019})},\ \Eprint {https://arxiv.org/abs/1906.09385} {arXiv:1906.09385
  [nucl-th]} \BibitemShut {NoStop}%
\bibitem [{\citenamefont {Becattini}\ \emph {et~al.}(2021)\citenamefont
  {Becattini}, \citenamefont {Buzzegoli}, \citenamefont {Inghirami},
  \citenamefont {Karpenko},\ and\ \citenamefont {Palermo}}]{Becattini:2021iol}%
  \BibitemOpen
  \bibfield  {author} {\bibinfo {author} {\bibfnamefont {F.}~\bibnamefont
  {Becattini}}, \bibinfo {author} {\bibfnamefont {M.}~\bibnamefont
  {Buzzegoli}}, \bibinfo {author} {\bibfnamefont {G.}~\bibnamefont
  {Inghirami}}, \bibinfo {author} {\bibfnamefont {I.}~\bibnamefont
  {Karpenko}},\ and\ \bibinfo {author} {\bibfnamefont {A.}~\bibnamefont
  {Palermo}},\ }\bibfield  {title} {\bibinfo {title} {{Local Polarization and
  Isothermal Local Equilibrium in Relativistic Heavy Ion Collisions}},\ }\href
  {https://doi.org/10.1103/PhysRevLett.127.272302} {\bibfield  {journal}
  {\bibinfo  {journal} {Phys. Rev. Lett.}\ }\textbf {\bibinfo {volume} {127}},\
  \bibinfo {pages} {272302} (\bibinfo {year} {2021})},\ \Eprint
  {https://arxiv.org/abs/2103.14621} {arXiv:2103.14621 [nucl-th]} \BibitemShut
  {NoStop}%
\bibitem [{\citenamefont {Fukushima}\ \emph {et~al.}(2026)\citenamefont
  {Fukushima}, \citenamefont {Pu},\ and\ \citenamefont
  {Wang}}]{Fukushima:2026lzd}%
  \BibitemOpen
  \bibfield  {author} {\bibinfo {author} {\bibfnamefont {K.}~\bibnamefont
  {Fukushima}}, \bibinfo {author} {\bibfnamefont {S.}~\bibnamefont {Pu}},\ and\
  \bibinfo {author} {\bibfnamefont {D.-L.}\ \bibnamefont {Wang}},\ }\bibfield
  {title} {\bibinfo {title} {{Local Spin Polarization in Anisotropic Gubser
  Flow: Suppression Mechanism and Formulation Dependence}},\ }\href@noop {} {\
  (\bibinfo {year} {2026})},\ \Eprint {https://arxiv.org/abs/2608.03945}
  {arXiv:2608.03945 [nucl-th]} \BibitemShut {NoStop}%
\bibitem [{\citenamefont {Chen}\ \emph
  {et~al.}(2025{\natexlab{a}})\citenamefont {Chen}, \citenamefont {Liang},
  \citenamefont {Ma}, \citenamefont {Sheng},\ and\ \citenamefont
  {Wang}}]{Chen:2024afy}%
  \BibitemOpen
  \bibfield  {author} {\bibinfo {author} {\bibfnamefont {J.-H.}\ \bibnamefont
  {Chen}}, \bibinfo {author} {\bibfnamefont {Z.-T.}\ \bibnamefont {Liang}},
  \bibinfo {author} {\bibfnamefont {Y.-G.}\ \bibnamefont {Ma}}, \bibinfo
  {author} {\bibfnamefont {X.-L.}\ \bibnamefont {Sheng}},\ and\ \bibinfo
  {author} {\bibfnamefont {Q.}~\bibnamefont {Wang}},\ }\bibfield  {title}
  {\bibinfo {title} {{Vector meson{\textquoteright}s spin alignments in high
  energy reactions}},\ }\href {https://doi.org/10.1007/s11433-024-2495-1}
  {\bibfield  {journal} {\bibinfo  {journal} {Sci. China Phys. Mech. Astron.}\
  }\textbf {\bibinfo {volume} {68}},\ \bibinfo {pages} {211001} (\bibinfo
  {year} {2025}{\natexlab{a}})},\ \Eprint {https://arxiv.org/abs/2407.06480}
  {arXiv:2407.06480 [hep-ph]} \BibitemShut {NoStop}%
\bibitem [{\citenamefont {Abdallah}\ \emph {et~al.}(2023)\citenamefont
  {Abdallah} \emph {et~al.}}]{STAR:2022fan}%
  \BibitemOpen
  \bibfield  {author} {\bibinfo {author} {\bibfnamefont {M.~S.}\ \bibnamefont
  {Abdallah}} \emph {et~al.} (\bibinfo {collaboration} {STAR}),\ }\bibfield
  {title} {\bibinfo {title} {{Pattern of global spin alignment of
  \ensuremath{\phi} and K$^{*0}$ mesons in heavy-ion collisions}},\ }\href
  {https://doi.org/10.1038/s41586-022-05557-5} {\bibfield  {journal} {\bibinfo
  {journal} {Nature}\ }\textbf {\bibinfo {volume} {614}},\ \bibinfo {pages}
  {244} (\bibinfo {year} {2023})}\BibitemShut {NoStop}%
\bibitem [{\citenamefont {Yang}\ \emph {et~al.}(2018)\citenamefont {Yang},
  \citenamefont {Fang}, \citenamefont {Wang},\ and\ \citenamefont
  {Wang}}]{Yang:2017sdk}%
  \BibitemOpen
  \bibfield  {author} {\bibinfo {author} {\bibfnamefont {Y.-G.}\ \bibnamefont
  {Yang}}, \bibinfo {author} {\bibfnamefont {R.-H.}\ \bibnamefont {Fang}},
  \bibinfo {author} {\bibfnamefont {Q.}~\bibnamefont {Wang}},\ and\ \bibinfo
  {author} {\bibfnamefont {X.-N.}\ \bibnamefont {Wang}},\ }\bibfield  {title}
  {\bibinfo {title} {{Quark coalescence model for polarized vector mesons and
  baryons}},\ }\href {https://doi.org/10.1103/PhysRevC.97.034917} {\bibfield
  {journal} {\bibinfo  {journal} {Phys. Rev. C}\ }\textbf {\bibinfo {volume}
  {97}},\ \bibinfo {pages} {034917} (\bibinfo {year} {2018})},\ \Eprint
  {https://arxiv.org/abs/1711.06008} {arXiv:1711.06008 [nucl-th]} \BibitemShut
  {NoStop}%
\bibitem [{\citenamefont {Sheng}\ \emph {et~al.}(2020)\citenamefont {Sheng},
  \citenamefont {Oliva},\ and\ \citenamefont {Wang}}]{Sheng:2019kmk}%
  \BibitemOpen
  \bibfield  {author} {\bibinfo {author} {\bibfnamefont {X.-L.}\ \bibnamefont
  {Sheng}}, \bibinfo {author} {\bibfnamefont {L.}~\bibnamefont {Oliva}},\ and\
  \bibinfo {author} {\bibfnamefont {Q.}~\bibnamefont {Wang}},\ }\bibfield
  {title} {\bibinfo {title} {{What can we learn from the global spin alignment
  of $\phi$ mesons in heavy-ion collisions?}},\ }\href
  {https://doi.org/10.1103/PhysRevD.101.096005} {\bibfield  {journal} {\bibinfo
   {journal} {Phys. Rev. D}\ }\textbf {\bibinfo {volume} {101}},\ \bibinfo
  {pages} {096005} (\bibinfo {year} {2020})},\ \bibinfo {note} {[Erratum:
  Phys.Rev.D 105, 099903 (2022)]}\BibitemShut {NoStop}%
\bibitem [{\citenamefont {Sheng}\ \emph
  {et~al.}(2024{\natexlab{a}})\citenamefont {Sheng}, \citenamefont {Yang},
  \citenamefont {Zou},\ and\ \citenamefont {Hou}}]{Sheng:2022ssp}%
  \BibitemOpen
  \bibfield  {author} {\bibinfo {author} {\bibfnamefont {X.-L.}\ \bibnamefont
  {Sheng}}, \bibinfo {author} {\bibfnamefont {S.-Y.}\ \bibnamefont {Yang}},
  \bibinfo {author} {\bibfnamefont {Y.-L.}\ \bibnamefont {Zou}},\ and\ \bibinfo
  {author} {\bibfnamefont {D.}~\bibnamefont {Hou}},\ }\bibfield  {title}
  {\bibinfo {title} {{Mass splitting and spin alignment for $\phi $ mesons in a
  magnetic field in NJL model}},\ }\href
  {https://doi.org/10.1140/epjc/s10052-024-12643-7} {\bibfield  {journal}
  {\bibinfo  {journal} {Eur. Phys. J. C}\ }\textbf {\bibinfo {volume} {84}},\
  \bibinfo {pages} {299} (\bibinfo {year} {2024}{\natexlab{a}})},\ \Eprint
  {https://arxiv.org/abs/2209.01872} {arXiv:2209.01872 [nucl-th]} \BibitemShut
  {NoStop}%
\bibitem [{\citenamefont {Wei}\ and\ \citenamefont
  {Huang}(2023)}]{Wei:2023pdf}%
  \BibitemOpen
  \bibfield  {author} {\bibinfo {author} {\bibfnamefont {M.}~\bibnamefont
  {Wei}}\ and\ \bibinfo {author} {\bibfnamefont {M.}~\bibnamefont {Huang}},\
  }\bibfield  {title} {\bibinfo {title} {{Spin alignment of vector mesons from
  quark dynamics in a rotating medium*}},\ }\href
  {https://doi.org/10.1088/1674-1137/acf036} {\bibfield  {journal} {\bibinfo
  {journal} {Chin. Phys. C}\ }\textbf {\bibinfo {volume} {47}},\ \bibinfo
  {pages} {104105} (\bibinfo {year} {2023})},\ \Eprint
  {https://arxiv.org/abs/2303.01897} {arXiv:2303.01897 [hep-ph]} \BibitemShut
  {NoStop}%
\bibitem [{\citenamefont {Yang}\ \emph {et~al.}(2025)\citenamefont {Yang},
  \citenamefont {Xie}, \citenamefont {Pu}, \citenamefont {Gao},\ and\
  \citenamefont {Wang}}]{Yang:2024fkn}%
  \BibitemOpen
  \bibfield  {author} {\bibinfo {author} {\bibfnamefont {S.-Z.}\ \bibnamefont
  {Yang}}, \bibinfo {author} {\bibfnamefont {X.-Q.}\ \bibnamefont {Xie}},
  \bibinfo {author} {\bibfnamefont {S.}~\bibnamefont {Pu}}, \bibinfo {author}
  {\bibfnamefont {J.-H.}\ \bibnamefont {Gao}},\ and\ \bibinfo {author}
  {\bibfnamefont {Q.}~\bibnamefont {Wang}},\ }\bibfield  {title} {\bibinfo
  {title} {{Spin alignment of vector mesons in local equilibrium by
  Zubarev{\textquoteright}s approach}},\ }\href
  {https://doi.org/10.1103/x9mp-qthg} {\bibfield  {journal} {\bibinfo
  {journal} {Phys. Rev. D}\ }\textbf {\bibinfo {volume} {112}},\ \bibinfo
  {pages} {094040} (\bibinfo {year} {2025})},\ \Eprint
  {https://arxiv.org/abs/2412.19400} {arXiv:2412.19400 [hep-ph]} \BibitemShut
  {NoStop}%
\bibitem [{\citenamefont {Zhang}\ \emph {et~al.}(2025)\citenamefont {Zhang},
  \citenamefont {Huang}, \citenamefont {Becattini},\ and\ \citenamefont
  {Sheng}}]{Zhang:2024mhs}%
  \BibitemOpen
  \bibfield  {author} {\bibinfo {author} {\bibfnamefont {Z.-H.}\ \bibnamefont
  {Zhang}}, \bibinfo {author} {\bibfnamefont {X.-G.}\ \bibnamefont {Huang}},
  \bibinfo {author} {\bibfnamefont {F.}~\bibnamefont {Becattini}},\ and\
  \bibinfo {author} {\bibfnamefont {X.-L.}\ \bibnamefont {Sheng}},\ }\bibfield
  {title} {\bibinfo {title} {{Vector and tensor spin polarization for vector
  bosons at local equilibrium}},\ }\href
  {https://doi.org/10.1007/JHEP07(2025)224} {\bibfield  {journal} {\bibinfo
  {journal} {JHEP}\ }\textbf {\bibinfo {volume} {07}},\ \bibinfo {pages}
  {224}},\ \Eprint {https://arxiv.org/abs/2412.19416} {arXiv:2412.19416
  [hep-ph]} \BibitemShut {NoStop}%
\bibitem [{\citenamefont {Sheng}\ \emph
  {et~al.}(2023{\natexlab{a}})\citenamefont {Sheng}, \citenamefont {Oliva},
  \citenamefont {Liang}, \citenamefont {Wang},\ and\ \citenamefont
  {Wang}}]{Sheng:2022wsy}%
  \BibitemOpen
  \bibfield  {author} {\bibinfo {author} {\bibfnamefont {X.-L.}\ \bibnamefont
  {Sheng}}, \bibinfo {author} {\bibfnamefont {L.}~\bibnamefont {Oliva}},
  \bibinfo {author} {\bibfnamefont {Z.-T.}\ \bibnamefont {Liang}}, \bibinfo
  {author} {\bibfnamefont {Q.}~\bibnamefont {Wang}},\ and\ \bibinfo {author}
  {\bibfnamefont {X.-N.}\ \bibnamefont {Wang}},\ }\bibfield  {title} {\bibinfo
  {title} {{Spin Alignment of Vector Mesons in Heavy-Ion Collisions}},\ }\href
  {https://doi.org/10.1103/PhysRevLett.131.042304} {\bibfield  {journal}
  {\bibinfo  {journal} {Phys. Rev. Lett.}\ }\textbf {\bibinfo {volume} {131}},\
  \bibinfo {pages} {042304} (\bibinfo {year} {2023}{\natexlab{a}})}\BibitemShut
  {NoStop}%
\bibitem [{\citenamefont {Wagner}\ \emph {et~al.}(2023)\citenamefont {Wagner},
  \citenamefont {Weickgenannt},\ and\ \citenamefont
  {Speranza}}]{Wagner:2022gza}%
  \BibitemOpen
  \bibfield  {author} {\bibinfo {author} {\bibfnamefont {D.}~\bibnamefont
  {Wagner}}, \bibinfo {author} {\bibfnamefont {N.}~\bibnamefont
  {Weickgenannt}},\ and\ \bibinfo {author} {\bibfnamefont {E.}~\bibnamefont
  {Speranza}},\ }\bibfield  {title} {\bibinfo {title} {{Generating tensor
  polarization from shear stress}},\ }\href
  {https://doi.org/10.1103/PhysRevResearch.5.013187} {\bibfield  {journal}
  {\bibinfo  {journal} {Phys. Rev. Res.}\ }\textbf {\bibinfo {volume} {5}},\
  \bibinfo {pages} {013187} (\bibinfo {year} {2023})},\ \Eprint
  {https://arxiv.org/abs/2207.01111} {arXiv:2207.01111 [nucl-th]} \BibitemShut
  {NoStop}%
\bibitem [{\citenamefont {Kumar}\ \emph {et~al.}(2023)\citenamefont {Kumar},
  \citenamefont {M{\"u}ller},\ and\ \citenamefont {Yang}}]{Kumar:2023ghs}%
  \BibitemOpen
  \bibfield  {author} {\bibinfo {author} {\bibfnamefont {A.}~\bibnamefont
  {Kumar}}, \bibinfo {author} {\bibfnamefont {B.}~\bibnamefont {M{\"u}ller}},\
  and\ \bibinfo {author} {\bibfnamefont {D.-L.}\ \bibnamefont {Yang}},\
  }\bibfield  {title} {\bibinfo {title} {{Spin alignment of vector mesons by
  glasma fields}},\ }\href {https://doi.org/10.1103/PhysRevD.108.016020}
  {\bibfield  {journal} {\bibinfo  {journal} {Phys. Rev. D}\ }\textbf {\bibinfo
  {volume} {108}},\ \bibinfo {pages} {016020} (\bibinfo {year} {2023})},\
  \Eprint {https://arxiv.org/abs/2304.04181} {arXiv:2304.04181 [nucl-th]}
  \BibitemShut {NoStop}%
\bibitem [{\citenamefont {Sheng}\ \emph
  {et~al.}(2024{\natexlab{b}})\citenamefont {Sheng}, \citenamefont {Zhao},
  \citenamefont {Li}, \citenamefont {Becattini},\ and\ \citenamefont
  {Hou}}]{Sheng:2024kgg}%
  \BibitemOpen
  \bibfield  {author} {\bibinfo {author} {\bibfnamefont {X.-L.}\ \bibnamefont
  {Sheng}}, \bibinfo {author} {\bibfnamefont {Y.-Q.}\ \bibnamefont {Zhao}},
  \bibinfo {author} {\bibfnamefont {S.-W.}\ \bibnamefont {Li}}, \bibinfo
  {author} {\bibfnamefont {F.}~\bibnamefont {Becattini}},\ and\ \bibinfo
  {author} {\bibfnamefont {D.}~\bibnamefont {Hou}},\ }\bibfield  {title}
  {\bibinfo {title} {{Holographic spin alignment for vector mesons}},\ }\href
  {https://doi.org/10.1103/PhysRevD.110.056047} {\bibfield  {journal} {\bibinfo
   {journal} {Phys. Rev. D}\ }\textbf {\bibinfo {volume} {110}},\ \bibinfo
  {pages} {056047} (\bibinfo {year} {2024}{\natexlab{b}})},\ \Eprint
  {https://arxiv.org/abs/2403.07522} {arXiv:2403.07522 [hep-ph]} \BibitemShut
  {NoStop}%
\bibitem [{\citenamefont {Dong}\ \emph {et~al.}(2026)\citenamefont {Dong},
  \citenamefont {Sheng}, \citenamefont {Yin}, \citenamefont {Rischke},\ and\
  \citenamefont {Wang}}]{Dong:2026uvl}%
  \BibitemOpen
  \bibfield  {author} {\bibinfo {author} {\bibfnamefont {W.-B.}\ \bibnamefont
  {Dong}}, \bibinfo {author} {\bibfnamefont {X.-L.}\ \bibnamefont {Sheng}},
  \bibinfo {author} {\bibfnamefont {Y.-L.}\ \bibnamefont {Yin}}, \bibinfo
  {author} {\bibfnamefont {D.~H.}\ \bibnamefont {Rischke}},\ and\ \bibinfo
  {author} {\bibfnamefont {Q.}~\bibnamefont {Wang}},\ }\bibfield  {title}
  {\bibinfo {title} {{Vector-Meson Spin Alignment from Anisotropic Quark or
  Hadron Coalescence}},\ }\href@noop {} {\  (\bibinfo {year} {2026})},\ \Eprint
  {https://arxiv.org/abs/2607.06138} {arXiv:2607.06138 [hep-ph]} \BibitemShut
  {NoStop}%
\bibitem [{\citenamefont {Sheng}\ \emph
  {et~al.}(2023{\natexlab{b}})\citenamefont {Sheng}, \citenamefont {Pu},\ and\
  \citenamefont {Wang}}]{Sheng:2023urn}%
  \BibitemOpen
  \bibfield  {author} {\bibinfo {author} {\bibfnamefont {X.-L.}\ \bibnamefont
  {Sheng}}, \bibinfo {author} {\bibfnamefont {S.}~\bibnamefont {Pu}},\ and\
  \bibinfo {author} {\bibfnamefont {Q.}~\bibnamefont {Wang}},\ }\bibfield
  {title} {\bibinfo {title} {{Momentum dependence of the spin alignment of the
  {\ensuremath{\phi}} meson}},\ }\href
  {https://doi.org/10.1103/PhysRevC.108.054902} {\bibfield  {journal} {\bibinfo
   {journal} {Phys. Rev. C}\ }\textbf {\bibinfo {volume} {108}},\ \bibinfo
  {pages} {054902} (\bibinfo {year} {2023}{\natexlab{b}})},\ \Eprint
  {https://arxiv.org/abs/2308.14038} {arXiv:2308.14038 [nucl-th]} \BibitemShut
  {NoStop}%
\bibitem [{\citenamefont {Sheng}\ and\ \citenamefont
  {Wang}(2025)}]{Sheng:2025bqy}%
  \BibitemOpen
  \bibfield  {author} {\bibinfo {author} {\bibfnamefont {X.-L.}\ \bibnamefont
  {Sheng}}\ and\ \bibinfo {author} {\bibfnamefont {Q.}~\bibnamefont {Wang}},\
  }\bibfield  {title} {\bibinfo {title} {{Spin alignment of vector mesons in
  heavy-ion collision}},\ }\href {https://doi.org/10.1016/j.jspc.2025.100111}
  {\bibfield  {journal} {\bibinfo  {journal} {J. Subatomic Part. Cosmol.}\
  }\textbf {\bibinfo {volume} {4}},\ \bibinfo {pages} {100111} (\bibinfo {year}
  {2025})},\ \Eprint {https://arxiv.org/abs/2507.04989} {arXiv:2507.04989
  [hep-ph]} \BibitemShut {NoStop}%
\bibitem [{\citenamefont {Sheng}\ \emph {et~al.}(2026)\citenamefont {Sheng},
  \citenamefont {Wu}, \citenamefont {Rischke},\ and\ \citenamefont
  {Wang}}]{Sheng:2025puj}%
  \BibitemOpen
  \bibfield  {author} {\bibinfo {author} {\bibfnamefont {X.-L.}\ \bibnamefont
  {Sheng}}, \bibinfo {author} {\bibfnamefont {X.-Y.}\ \bibnamefont {Wu}},
  \bibinfo {author} {\bibfnamefont {D.~H.}\ \bibnamefont {Rischke}},\ and\
  \bibinfo {author} {\bibfnamefont {X.-N.}\ \bibnamefont {Wang}},\ }\bibfield
  {title} {\bibinfo {title} {{Hyperon Spin Correlation in High-Energy Heavy-Ion
  Collisions}},\ }\href {https://doi.org/10.1103/z5kk-98my} {\bibfield
  {journal} {\bibinfo  {journal} {Phys. Rev. Lett.}\ }\textbf {\bibinfo
  {volume} {136}},\ \bibinfo {pages} {082301} (\bibinfo {year} {2026})},\
  \Eprint {https://arxiv.org/abs/2508.03496} {arXiv:2508.03496 [hep-ph]}
  \BibitemShut {NoStop}%
\bibitem [{\citenamefont {Liu}\ and\ \citenamefont {Xu}(2024)}]{Liu:2023nkm}%
  \BibitemOpen
  \bibfield  {author} {\bibinfo {author} {\bibfnamefont {R.-J.}\ \bibnamefont
  {Liu}}\ and\ \bibinfo {author} {\bibfnamefont {J.}~\bibnamefont {Xu}},\
  }\bibfield  {title} {\bibinfo {title} {{Spin dynamics in intermediate-energy
  heavy-ion collisions with rigorous angular momentum conservation}},\ }\href
  {https://doi.org/10.1103/PhysRevC.109.014615} {\bibfield  {journal} {\bibinfo
   {journal} {Phys. Rev. C}\ }\textbf {\bibinfo {volume} {109}},\ \bibinfo
  {pages} {014615} (\bibinfo {year} {2024})}\BibitemShut {NoStop}%
\bibitem [{\citenamefont {Sun}\ \emph {et~al.}(2025)\citenamefont {Sun},
  \citenamefont {Liu}, \citenamefont {Zheng}, \citenamefont {Chen},
  \citenamefont {Ko},\ and\ \citenamefont {Ma}}]{Sun:2025oib}%
  \BibitemOpen
  \bibfield  {author} {\bibinfo {author} {\bibfnamefont {K.-J.}\ \bibnamefont
  {Sun}}, \bibinfo {author} {\bibfnamefont {D.-N.}\ \bibnamefont {Liu}},
  \bibinfo {author} {\bibfnamefont {Y.-P.}\ \bibnamefont {Zheng}}, \bibinfo
  {author} {\bibfnamefont {J.-H.}\ \bibnamefont {Chen}}, \bibinfo {author}
  {\bibfnamefont {C.~M.}\ \bibnamefont {Ko}},\ and\ \bibinfo {author}
  {\bibfnamefont {Y.-G.}\ \bibnamefont {Ma}},\ }\bibfield  {title} {\bibinfo
  {title} {{Deciphering Hypertriton and Antihypertriton Spins from Their Global
  Polarizations in Heavy-Ion Collisions}},\ }\href
  {https://doi.org/10.1103/PhysRevLett.134.022301} {\bibfield  {journal}
  {\bibinfo  {journal} {Phys. Rev. Lett.}\ }\textbf {\bibinfo {volume} {134}},\
  \bibinfo {pages} {022301} (\bibinfo {year} {2025})}\BibitemShut {NoStop}%
\bibitem [{\citenamefont {Liu}\ \emph {et~al.}(2026)\citenamefont {Liu},
  \citenamefont {Zheng}, \citenamefont {Zhou}, \citenamefont {Chen},
  \citenamefont {Ko}, \citenamefont {Ma}, \citenamefont {Sun},\ and\
  \citenamefont {Zhang}}]{Liu:2026twp}%
  \BibitemOpen
  \bibfield  {author} {\bibinfo {author} {\bibfnamefont {D.-N.}\ \bibnamefont
  {Liu}}, \bibinfo {author} {\bibfnamefont {Y.-P.}\ \bibnamefont {Zheng}},
  \bibinfo {author} {\bibfnamefont {W.-H.}\ \bibnamefont {Zhou}}, \bibinfo
  {author} {\bibfnamefont {J.-H.}\ \bibnamefont {Chen}}, \bibinfo {author}
  {\bibfnamefont {C.~M.}\ \bibnamefont {Ko}}, \bibinfo {author} {\bibfnamefont
  {Y.-G.}\ \bibnamefont {Ma}}, \bibinfo {author} {\bibfnamefont {K.-J.}\
  \bibnamefont {Sun}},\ and\ \bibinfo {author} {\bibfnamefont {S.}~\bibnamefont
  {Zhang}},\ }\bibfield  {title} {\bibinfo {title} {{Unraveling proton spin
  polarization through hypertriton production in heavy-ion collisions}},\
  }\href {https://doi.org/10.1103/dvz5-x9s9} {\bibfield  {journal} {\bibinfo
  {journal} {Phys. Rev. Res.}\ }\textbf {\bibinfo {volume} {8}},\ \bibinfo
  {pages} {033057} (\bibinfo {year} {2026})}\BibitemShut {NoStop}%
\bibitem [{\citenamefont {Zheng}\ \emph {et~al.}(2026)\citenamefont {Zheng},
  \citenamefont {Liu}, \citenamefont {Chen}, \citenamefont {Chen},
  \citenamefont {Ko}, \citenamefont {Ma}, \citenamefont {Sun}, \citenamefont
  {Xu},\ and\ \citenamefont {Zhou}}]{Zheng:2025ngn}%
  \BibitemOpen
  \bibfield  {author} {\bibinfo {author} {\bibfnamefont {Y.-P.}\ \bibnamefont
  {Zheng}}, \bibinfo {author} {\bibfnamefont {D.-N.}\ \bibnamefont {Liu}},
  \bibinfo {author} {\bibfnamefont {L.-W.}\ \bibnamefont {Chen}}, \bibinfo
  {author} {\bibfnamefont {J.-H.}\ \bibnamefont {Chen}}, \bibinfo {author}
  {\bibfnamefont {C.~M.}\ \bibnamefont {Ko}}, \bibinfo {author} {\bibfnamefont
  {Y.-G.}\ \bibnamefont {Ma}}, \bibinfo {author} {\bibfnamefont {K.-J.}\
  \bibnamefont {Sun}}, \bibinfo {author} {\bibfnamefont {J.}~\bibnamefont
  {Xu}},\ and\ \bibinfo {author} {\bibfnamefont {B.}~\bibnamefont {Zhou}},\
  }\bibfield  {title} {\bibinfo {title} {{Global spin alignment of (anti-)Li4
  in noncentral heavy-ion collisions}},\ }\href
  {https://doi.org/10.1103/gb8k-5vg6} {\bibfield  {journal} {\bibinfo
  {journal} {Phys. Rev. C}\ }\textbf {\bibinfo {volume} {113}},\ \bibinfo
  {pages} {054906} (\bibinfo {year} {2026})},\ \Eprint
  {https://arxiv.org/abs/2509.15286} {arXiv:2509.15286 [nucl-th]} \BibitemShut
  {NoStop}%
\bibitem [{\citenamefont {Pilkuhn}(1967)}]{pilkuhn1967interaction}%
  \BibitemOpen
  \bibfield  {author} {\bibinfo {author} {\bibfnamefont {H.}~\bibnamefont
  {Pilkuhn}},\ }\href@noop {} {\emph {\bibinfo {title} {The Interaction of
  Hadrons}}}\ (\bibinfo  {publisher} {North-Holland Publishing Company},\
  \bibinfo {address} {Amsterdam},\ \bibinfo {year} {1967})\BibitemShut
  {NoStop}%
\bibitem [{\citenamefont {Fano}(1957)}]{Fano:1957zz}%
  \BibitemOpen
  \bibfield  {author} {\bibinfo {author} {\bibfnamefont {U.}~\bibnamefont
  {Fano}},\ }\bibfield  {title} {\bibinfo {title} {{Description of States in
  Quantum Mechanics by Density Matrix and Operator Techniques}},\ }\href
  {https://doi.org/10.1103/RevModPhys.29.74} {\bibfield  {journal} {\bibinfo
  {journal} {Rev. Mod. Phys.}\ }\textbf {\bibinfo {volume} {29}},\ \bibinfo
  {pages} {74} (\bibinfo {year} {1957})}\BibitemShut {NoStop}%
\bibitem [{\citenamefont {Rose}(1957)}]{PhysRev.108.362}%
  \BibitemOpen
  \bibfield  {author} {\bibinfo {author} {\bibfnamefont {M.~E.}\ \bibnamefont
  {Rose}},\ }\bibfield  {title} {\bibinfo {title} {Statistical tensors for
  oriented nuclei},\ }\href {https://doi.org/10.1103/PhysRev.108.362}
  {\bibfield  {journal} {\bibinfo  {journal} {Phys. Rev.}\ }\textbf {\bibinfo
  {volume} {108}},\ \bibinfo {pages} {362} (\bibinfo {year}
  {1957})}\BibitemShut {NoStop}%
\bibitem [{\citenamefont {Fano}\ and\ \citenamefont
  {Racah}(1959)}]{FanoRacah1959}%
  \BibitemOpen
  \bibfield  {author} {\bibinfo {author} {\bibfnamefont {U.}~\bibnamefont
  {Fano}}\ and\ \bibinfo {author} {\bibfnamefont {G.}~\bibnamefont {Racah}},\
  }\href@noop {} {\emph {\bibinfo {title} {Irreducible Tensorial Sets}}},\
  \bibinfo {series} {Pure and Applied Physics}, Vol.~\bibinfo {volume} {4}\
  (\bibinfo  {publisher} {Academic Press},\ \bibinfo {address} {New York},\
  \bibinfo {year} {1959})\BibitemShut {NoStop}%
\bibitem [{\citenamefont {Devanathan}(2002)}]{Devanathan2002}%
  \BibitemOpen
  \bibfield  {author} {\bibinfo {author} {\bibfnamefont {V.}~\bibnamefont
  {Devanathan}},\ }\href {https://doi.org/10.1007/0-306-47123-X} {\emph
  {\bibinfo {title} {Angular Momentum Techniques in Quantum Mechanics}}},\
  \bibinfo {series} {Fundamental Theories of Physics}, Vol.\ \bibinfo {volume}
  {108}\ (\bibinfo  {publisher} {Kluwer Academic Publishers},\ \bibinfo
  {address} {Dordrecht},\ \bibinfo {year} {2002})\BibitemShut {NoStop}%
\bibitem [{\citenamefont {Becattini}\ \emph {et~al.}(2017)\citenamefont
  {Becattini}, \citenamefont {Karpenko}, \citenamefont {Lisa}, \citenamefont
  {Upsal},\ and\ \citenamefont {Voloshin}}]{Becattini:2016gvu}%
  \BibitemOpen
  \bibfield  {author} {\bibinfo {author} {\bibfnamefont {F.}~\bibnamefont
  {Becattini}}, \bibinfo {author} {\bibfnamefont {I.}~\bibnamefont {Karpenko}},
  \bibinfo {author} {\bibfnamefont {M.}~\bibnamefont {Lisa}}, \bibinfo {author}
  {\bibfnamefont {I.}~\bibnamefont {Upsal}},\ and\ \bibinfo {author}
  {\bibfnamefont {S.}~\bibnamefont {Voloshin}},\ }\bibfield  {title} {\bibinfo
  {title} {{Global hyperon polarization at local thermodynamic equilibrium with
  vorticity, magnetic field and feed-down}},\ }\href
  {https://doi.org/10.1103/PhysRevC.95.054902} {\bibfield  {journal} {\bibinfo
  {journal} {Phys. Rev. C}\ }\textbf {\bibinfo {volume} {95}},\ \bibinfo
  {pages} {054902} (\bibinfo {year} {2017})}\BibitemShut {NoStop}%
\bibitem [{\citenamefont {Tilley}\ \emph {et~al.}(1992)\citenamefont {Tilley},
  \citenamefont {Weller},\ and\ \citenamefont {Hale}}]{Tilley:1992zz}%
  \BibitemOpen
  \bibfield  {author} {\bibinfo {author} {\bibfnamefont {D.~R.}\ \bibnamefont
  {Tilley}}, \bibinfo {author} {\bibfnamefont {H.~R.}\ \bibnamefont {Weller}},\
  and\ \bibinfo {author} {\bibfnamefont {G.~M.}\ \bibnamefont {Hale}},\
  }\bibfield  {title} {\bibinfo {title} {{Energy levels of light nuclei A =
  4}},\ }\href {https://doi.org/10.1016/0375-9474(92)90635-W} {\bibfield
  {journal} {\bibinfo  {journal} {Nucl. Phys. A}\ }\textbf {\bibinfo {volume}
  {541}},\ \bibinfo {pages} {1} (\bibinfo {year} {1992})}\BibitemShut {NoStop}%
\bibitem [{\citenamefont {Vovchenko}\ \emph {et~al.}(2020)\citenamefont
  {Vovchenko}, \citenamefont {D\"onigus}, \citenamefont {Kardan}, \citenamefont
  {Lorenz},\ and\ \citenamefont {Stoecker}}]{Vovchenko:2020dmv}%
  \BibitemOpen
  \bibfield  {author} {\bibinfo {author} {\bibfnamefont {V.}~\bibnamefont
  {Vovchenko}}, \bibinfo {author} {\bibfnamefont {B.}~\bibnamefont
  {D\"onigus}}, \bibinfo {author} {\bibfnamefont {B.}~\bibnamefont {Kardan}},
  \bibinfo {author} {\bibfnamefont {M.}~\bibnamefont {Lorenz}},\ and\ \bibinfo
  {author} {\bibfnamefont {H.}~\bibnamefont {Stoecker}},\ }\bibfield  {title}
  {\bibinfo {title} {{Feeddown contributions from unstable nuclei in
  relativistic heavy-ion collisions}},\ }\href
  {https://doi.org/10.1016/j.physletb.2020.135746} {\bibfield  {journal}
  {\bibinfo  {journal} {Phys. Lett. B}\ }\textbf {\bibinfo {volume} {809}},\
  \bibinfo {pages} {135746} (\bibinfo {year} {2020})}\BibitemShut {NoStop}%
\bibitem [{\citenamefont {Tilley}\ \emph {et~al.}(2002)\citenamefont {Tilley},
  \citenamefont {Cheves}, \citenamefont {Godwin}, \citenamefont {Hale},
  \citenamefont {Hofmann}, \citenamefont {Kelley}, \citenamefont {Sheu},\ and\
  \citenamefont {Weller}}]{Tilley:2002vg}%
  \BibitemOpen
  \bibfield  {author} {\bibinfo {author} {\bibfnamefont {D.~R.}\ \bibnamefont
  {Tilley}}, \bibinfo {author} {\bibfnamefont {C.~M.}\ \bibnamefont {Cheves}},
  \bibinfo {author} {\bibfnamefont {J.~L.}\ \bibnamefont {Godwin}}, \bibinfo
  {author} {\bibfnamefont {G.~M.}\ \bibnamefont {Hale}}, \bibinfo {author}
  {\bibfnamefont {H.~M.}\ \bibnamefont {Hofmann}}, \bibinfo {author}
  {\bibfnamefont {J.~H.}\ \bibnamefont {Kelley}}, \bibinfo {author}
  {\bibfnamefont {C.~G.}\ \bibnamefont {Sheu}},\ and\ \bibinfo {author}
  {\bibfnamefont {H.~R.}\ \bibnamefont {Weller}},\ }\bibfield  {title}
  {\bibinfo {title} {{Energy levels of light nuclei A=5, A=6, A=7}},\ }\href
  {https://doi.org/10.1016/S0375-9474(02)00597-3} {\bibfield  {journal}
  {\bibinfo  {journal} {Nucl. Phys. A}\ }\textbf {\bibinfo {volume} {708}},\
  \bibinfo {pages} {3} (\bibinfo {year} {2002})}\BibitemShut {NoStop}%
\bibitem [{\citenamefont {Zhu}\ \emph {et~al.}(1995)\citenamefont {Zhu},
  \citenamefont {Lynch}, \citenamefont {Bowman}, \citenamefont {de~Souza},
  \citenamefont {Gelbke}, \citenamefont {Kim}, \citenamefont {Phair},
  \citenamefont {Tsang}, \citenamefont {Williams},\ and\ \citenamefont
  {Xu}}]{Zhu:1995zz}%
  \BibitemOpen
  \bibfield  {author} {\bibinfo {author} {\bibfnamefont {F.}~\bibnamefont
  {Zhu}}, \bibinfo {author} {\bibfnamefont {W.~G.}\ \bibnamefont {Lynch}},
  \bibinfo {author} {\bibfnamefont {D.~R.}\ \bibnamefont {Bowman}}, \bibinfo
  {author} {\bibfnamefont {R.~T.}\ \bibnamefont {de~Souza}}, \bibinfo {author}
  {\bibfnamefont {C.~K.}\ \bibnamefont {Gelbke}}, \bibinfo {author}
  {\bibfnamefont {Y.~D.}\ \bibnamefont {Kim}}, \bibinfo {author} {\bibfnamefont
  {L.}~\bibnamefont {Phair}}, \bibinfo {author} {\bibfnamefont {M.~B.}\
  \bibnamefont {Tsang}}, \bibinfo {author} {\bibfnamefont {C.}~\bibnamefont
  {Williams}},\ and\ \bibinfo {author} {\bibfnamefont {H.~M.}\ \bibnamefont
  {Xu}},\ }\bibfield  {title} {\bibinfo {title} {{Impact parameter selected
  excited state populations for Ar-36 + Au-197 reactions at E/A=35 MeV}},\
  }\href {https://doi.org/10.1103/PhysRevC.52.784} {\bibfield  {journal}
  {\bibinfo  {journal} {Phys. Rev. C}\ }\textbf {\bibinfo {volume} {52}},\
  \bibinfo {pages} {784} (\bibinfo {year} {1995})}\BibitemShut {NoStop}%
\bibitem [{\citenamefont {Kondev}\ \emph {et~al.}(2021)\citenamefont {Kondev},
  \citenamefont {Wang}, \citenamefont {Huang}, \citenamefont {Naimi},\ and\
  \citenamefont {Audi}}]{Kondev:2021lzi}%
  \BibitemOpen
  \bibfield  {author} {\bibinfo {author} {\bibfnamefont {F.~G.}\ \bibnamefont
  {Kondev}}, \bibinfo {author} {\bibfnamefont {M.}~\bibnamefont {Wang}},
  \bibinfo {author} {\bibfnamefont {W.~J.}\ \bibnamefont {Huang}}, \bibinfo
  {author} {\bibfnamefont {S.}~\bibnamefont {Naimi}},\ and\ \bibinfo {author}
  {\bibfnamefont {G.}~\bibnamefont {Audi}},\ }\bibfield  {title} {\bibinfo
  {title} {{The NUBASE2020 evaluation of nuclear physics properties}},\ }\href
  {https://doi.org/10.1088/1674-1137/abddae} {\bibfield  {journal} {\bibinfo
  {journal} {Chin. Phys. C}\ }\textbf {\bibinfo {volume} {45}},\ \bibinfo
  {pages} {030001} (\bibinfo {year} {2021})}\BibitemShut {NoStop}%
\bibitem [{\citenamefont {Linares~Fernandez}\ \emph {et~al.}(2023)\citenamefont
  {Linares~Fernandez}, \citenamefont {P{\l}oszajczak},\ and\ \citenamefont
  {Michel}}]{LinaresFernandez:2023pdn}%
  \BibitemOpen
  \bibfield  {author} {\bibinfo {author} {\bibfnamefont {J.~P.}\ \bibnamefont
  {Linares~Fernandez}}, \bibinfo {author} {\bibfnamefont {M.}~\bibnamefont
  {P{\l}oszajczak}},\ and\ \bibinfo {author} {\bibfnamefont {N.}~\bibnamefont
  {Michel}},\ }\bibfield  {title} {\bibinfo {title} {{Gamow Shell Model
  Description of \(^7\)Li and Elastic Scattering Reaction
  \(^4\)He(\(^3\)H,\(^3\)H)\(^4\)He}},\ }\href
  {https://doi.org/10.5506/APhysPolBSupp.16.4-A22} {\bibfield  {journal}
  {\bibinfo  {journal} {Acta Phys. Polon. Supp.}\ }\textbf {\bibinfo {volume}
  {16}},\ \bibinfo {pages} {22} (\bibinfo {year} {2023})},\ \Eprint
  {https://arxiv.org/abs/2304.00602} {arXiv:2304.00602 [nucl-th]} \BibitemShut
  {NoStop}%
\bibitem [{\citenamefont {Tilley}\ \emph {et~al.}(2004)\citenamefont {Tilley},
  \citenamefont {Kelley}, \citenamefont {Godwin}, \citenamefont {Millener},
  \citenamefont {Purcell}, \citenamefont {Sheu},\ and\ \citenamefont
  {Weller}}]{Tilley:2004zz}%
  \BibitemOpen
  \bibfield  {author} {\bibinfo {author} {\bibfnamefont {D.~R.}\ \bibnamefont
  {Tilley}}, \bibinfo {author} {\bibfnamefont {J.~H.}\ \bibnamefont {Kelley}},
  \bibinfo {author} {\bibfnamefont {J.~L.}\ \bibnamefont {Godwin}}, \bibinfo
  {author} {\bibfnamefont {D.~J.}\ \bibnamefont {Millener}}, \bibinfo {author}
  {\bibfnamefont {J.~E.}\ \bibnamefont {Purcell}}, \bibinfo {author}
  {\bibfnamefont {C.~G.}\ \bibnamefont {Sheu}},\ and\ \bibinfo {author}
  {\bibfnamefont {H.~R.}\ \bibnamefont {Weller}},\ }\bibfield  {title}
  {\bibinfo {title} {{Energy levels of light nuclei A=8,9,10}},\ }\href
  {https://doi.org/10.1016/j.nuclphysa.2004.09.059} {\bibfield  {journal}
  {\bibinfo  {journal} {Nucl. Phys. A}\ }\textbf {\bibinfo {volume} {745}},\
  \bibinfo {pages} {155} (\bibinfo {year} {2004})}\BibitemShut {NoStop}%
\bibitem [{\citenamefont {Brown}\ \emph {et~al.}(2017)\citenamefont {Brown}
  \emph {et~al.}}]{Brown:2017qjc}%
  \BibitemOpen
  \bibfield  {author} {\bibinfo {author} {\bibfnamefont {K.~W.}\ \bibnamefont
  {Brown}} \emph {et~al.},\ }\bibfield  {title} {\bibinfo {title}
  {{Proton-decaying states in light nuclei and the first observation of
  $^{17}$Na}},\ }\href {https://doi.org/10.1103/PhysRevC.95.044326} {\bibfield
  {journal} {\bibinfo  {journal} {Phys. Rev. C}\ }\textbf {\bibinfo {volume}
  {95}},\ \bibinfo {pages} {044326} (\bibinfo {year} {2017})}\BibitemShut
  {NoStop}%
\bibitem [{\citenamefont {Navratil}\ \emph {et~al.}(2010)\citenamefont
  {Navratil}, \citenamefont {Roth},\ and\ \citenamefont
  {Quaglioni}}]{Navratil:2010jn}%
  \BibitemOpen
  \bibfield  {author} {\bibinfo {author} {\bibfnamefont {P.}~\bibnamefont
  {Navratil}}, \bibinfo {author} {\bibfnamefont {R.}~\bibnamefont {Roth}},\
  and\ \bibinfo {author} {\bibfnamefont {S.}~\bibnamefont {Quaglioni}},\
  }\bibfield  {title} {\bibinfo {title} {{Ab initio many-body calculations of
  nucleon scattering on $^4He, ^7Li, ^7Be, ^{12}C and ^{16}$O}},\ }\href
  {https://doi.org/10.1103/PhysRevC.82.034609} {\bibfield  {journal} {\bibinfo
  {journal} {Phys. Rev. C}\ }\textbf {\bibinfo {volume} {82}},\ \bibinfo
  {pages} {034609} (\bibinfo {year} {2010})},\ \Eprint
  {https://arxiv.org/abs/1007.0525} {arXiv:1007.0525 [nucl-th]} \BibitemShut
  {NoStop}%
\bibitem [{\citenamefont {Yang}\ \emph {et~al.}(2022)\citenamefont {Yang} \emph
  {et~al.}}]{yang2022breakup}%
  \BibitemOpen
  \bibfield  {author} {\bibinfo {author} {\bibfnamefont {L.}~\bibnamefont
  {Yang}} \emph {et~al.},\ }\bibfield  {title} {\bibinfo {title} {Breakup of
  the proton halo nucleus $^8b$ near barrier energies},\ }\bibfield  {journal}
  {\bibinfo  {journal} {Nature Communications}\ }\textbf {\bibinfo {volume}
  {13}},\ \href {https://doi.org/10.1038/s41467-022-34767-8}
  {10.1038/s41467-022-34767-8} (\bibinfo {year} {2022})\BibitemShut {NoStop}%
\bibitem [{\citenamefont {Kekelidze}\ \emph {et~al.}(2016)\citenamefont
  {Kekelidze}, \citenamefont {Lednicky}, \citenamefont {Matveev}, \citenamefont
  {Meshkov}, \citenamefont {Sorin},\ and\ \citenamefont
  {Trubnikov}}]{Kekelidze:2016hhw}%
  \BibitemOpen
  \bibfield  {author} {\bibinfo {author} {\bibfnamefont {V.~D.}\ \bibnamefont
  {Kekelidze}}, \bibinfo {author} {\bibfnamefont {R.}~\bibnamefont {Lednicky}},
  \bibinfo {author} {\bibfnamefont {V.~A.}\ \bibnamefont {Matveev}}, \bibinfo
  {author} {\bibfnamefont {I.~N.}\ \bibnamefont {Meshkov}}, \bibinfo {author}
  {\bibfnamefont {A.~S.}\ \bibnamefont {Sorin}},\ and\ \bibinfo {author}
  {\bibfnamefont {G.~V.}\ \bibnamefont {Trubnikov}},\ }\bibfield  {title}
  {\bibinfo {title} {{Three stages of the NICA accelerator complex}},\ }\href
  {https://doi.org/10.1140/epja/i2016-16211-2} {\bibfield  {journal} {\bibinfo
  {journal} {Eur. Phys. J. A}\ }\textbf {\bibinfo {volume} {52}},\ \bibinfo
  {pages} {211} (\bibinfo {year} {2016})}\BibitemShut {NoStop}%
\bibitem [{\citenamefont {Durante}\ \emph {et~al.}(2019)\citenamefont {Durante}
  \emph {et~al.}}]{Durante:2019hzd}%
  \BibitemOpen
  \bibfield  {author} {\bibinfo {author} {\bibfnamefont {M.}~\bibnamefont
  {Durante}} \emph {et~al.},\ }\bibfield  {title} {\bibinfo {title} {{All the
  fun of the FAIR: fundamental physics at the facility for antiproton and ion
  research}},\ }\href {https://doi.org/10.1088/1402-4896/aaf93f} {\bibfield
  {journal} {\bibinfo  {journal} {Phys. Scripta}\ }\textbf {\bibinfo {volume}
  {94}},\ \bibinfo {pages} {033001} (\bibinfo {year} {2019})},\ \Eprint
  {https://arxiv.org/abs/1903.05693} {arXiv:1903.05693 [nucl-th]} \BibitemShut
  {NoStop}%
\bibitem [{\citenamefont {Zhou}\ and\ \citenamefont
  {Yang}(2022)}]{Zhou:2022pxl}%
  \BibitemOpen
  \bibfield  {author} {\bibinfo {author} {\bibfnamefont {X.}~\bibnamefont
  {Zhou}}\ and\ \bibinfo {author} {\bibfnamefont {J.}~\bibnamefont {Yang}}
  (\bibinfo {collaboration} {HIAF project Team}),\ }\bibfield  {title}
  {\bibinfo {title} {{Status of the high-intensity heavy-ion accelerator
  facility in China}},\ }\href {https://doi.org/10.1007/s43673-022-00064-1}
  {\bibfield  {journal} {\bibinfo  {journal} {AAPPS Bull.}\ }\textbf {\bibinfo
  {volume} {32}},\ \bibinfo {pages} {35} (\bibinfo {year} {2022})}\BibitemShut
  {NoStop}%
\bibitem [{\citenamefont {Bai}\ \emph {et~al.}(2026)\citenamefont {Bai} \emph
  {et~al.}}]{Bai:2026syt}%
  \BibitemOpen
  \bibfield  {author} {\bibinfo {author} {\bibfnamefont {X.}~\bibnamefont
  {Bai}} \emph {et~al.},\ }\bibfield  {title} {\bibinfo {title}
  {{Hyperon-Nucleon Spectrometer}},\ }\href@noop {} {\  (\bibinfo {year}
  {2026})},\ \Eprint {https://arxiv.org/abs/2606.06553} {arXiv:2606.06553
  [physics.ins-det]} \BibitemShut {NoStop}%
\bibitem [{\citenamefont {Lv}\ \emph {et~al.}(2024)\citenamefont {Lv},
  \citenamefont {Yu}, \citenamefont {Liang}, \citenamefont {Wang},\ and\
  \citenamefont {Wang}}]{Lv:2024uev}%
  \BibitemOpen
  \bibfield  {author} {\bibinfo {author} {\bibfnamefont {J.-p.}\ \bibnamefont
  {Lv}}, \bibinfo {author} {\bibfnamefont {Z.-h.}\ \bibnamefont {Yu}}, \bibinfo
  {author} {\bibfnamefont {Z.-t.}\ \bibnamefont {Liang}}, \bibinfo {author}
  {\bibfnamefont {Q.}~\bibnamefont {Wang}},\ and\ \bibinfo {author}
  {\bibfnamefont {X.-N.}\ \bibnamefont {Wang}},\ }\bibfield  {title} {\bibinfo
  {title} {{Global quark spin correlations in relativistic heavy ion
  collisions}},\ }\href {https://doi.org/10.1103/PhysRevD.109.114003}
  {\bibfield  {journal} {\bibinfo  {journal} {Phys. Rev. D}\ }\textbf {\bibinfo
  {volume} {109}},\ \bibinfo {pages} {114003} (\bibinfo {year}
  {2024})}\BibitemShut {NoStop}%
\bibitem [{\citenamefont {Chen}\ \emph
  {et~al.}(2025{\natexlab{b}})\citenamefont {Chen}, \citenamefont {Fu},
  \citenamefont {Huang},\ and\ \citenamefont {Ma}}]{Chen:2024hki}%
  \BibitemOpen
  \bibfield  {author} {\bibinfo {author} {\bibfnamefont {H.-L.}\ \bibnamefont
  {Chen}}, \bibinfo {author} {\bibfnamefont {W.-j.}\ \bibnamefont {Fu}},
  \bibinfo {author} {\bibfnamefont {X.-G.}\ \bibnamefont {Huang}},\ and\
  \bibinfo {author} {\bibfnamefont {G.-L.}\ \bibnamefont {Ma}},\ }\bibfield
  {title} {\bibinfo {title} {{Fluctuations and Correlations of Quark Spin in
  Hot and Dense QCD Matter}},\ }\href {https://doi.org/10.1103/g1bh-85h4}
  {\bibfield  {journal} {\bibinfo  {journal} {Phys. Rev. Lett.}\ }\textbf
  {\bibinfo {volume} {135}},\ \bibinfo {pages} {032302} (\bibinfo {year}
  {2025}{\natexlab{b}})}\BibitemShut {NoStop}%
\bibitem [{\citenamefont {Tang}(2025)}]{Tang:2025oav}%
  \BibitemOpen
  \bibfield  {author} {\bibinfo {author} {\bibfnamefont {A.}~\bibnamefont
  {Tang}},\ }\bibfield  {title} {\bibinfo {title} {{Probing spin and lifetime
  correlations in entangled hyperon-antihyperon pairs}},\ }\href
  {https://doi.org/10.1016/j.physletb.2025.139820} {\bibfield  {journal}
  {\bibinfo  {journal} {Phys. Lett. B}\ }\textbf {\bibinfo {volume} {868}},\
  \bibinfo {pages} {139820} (\bibinfo {year} {2025})}\BibitemShut {NoStop}%
\bibitem [{\citenamefont {Aboona}\ \emph {et~al.}(2026)\citenamefont {Aboona}
  \emph {et~al.}}]{STAR:2025njp}%
  \BibitemOpen
  \bibfield  {author} {\bibinfo {author} {\bibfnamefont {B.~E.}\ \bibnamefont
  {Aboona}} \emph {et~al.} (\bibinfo {collaboration} {STAR}),\ }\bibfield
  {title} {\bibinfo {title} {{Measuring spin correlation between quarks during
  QCD confinement}},\ }\href {https://doi.org/10.1038/s41586-025-09920-0}
  {\bibfield  {journal} {\bibinfo  {journal} {Nature}\ }\textbf {\bibinfo
  {volume} {650}},\ \bibinfo {pages} {65} (\bibinfo {year} {2026})},\ \Eprint
  {https://arxiv.org/abs/2506.05499} {arXiv:2506.05499 [hep-ex]} \BibitemShut
  {NoStop}%
\bibitem [{\citenamefont {Varshalovich}\ \emph {et~al.}(1988)\citenamefont
  {Varshalovich}, \citenamefont {Moskalev},\ and\ \citenamefont
  {Khersonskii}}]{Varshalovich:1988ifq}%
  \BibitemOpen
  \bibfield  {author} {\bibinfo {author} {\bibfnamefont {D.~A.}\ \bibnamefont
  {Varshalovich}}, \bibinfo {author} {\bibfnamefont {A.~N.}\ \bibnamefont
  {Moskalev}},\ and\ \bibinfo {author} {\bibfnamefont {V.~K.}\ \bibnamefont
  {Khersonskii}},\ }\href {https://doi.org/10.1142/0270} {\emph {\bibinfo
  {title} {{Quantum Theory of Angular Momentum}: {Irreducible Tensors,
  Spherical Harmonics, Vector Coupling Coefficients, 3nj Symbols}}}}\ (\bibinfo
   {publisher} {World Scientific Publishing Company},\ \bibinfo {year}
  {1988})\BibitemShut {NoStop}%
\end{thebibliography}
%

\end{document}